\documentclass[aps,prl,twocolumn,superscriptaddress]{revtex4-2}
\usepackage{graphicx,xcolor,amsmath,url,placeins}

\definecolor{needcol}{HTML}{C0392B}
\definecolor{notecol}{HTML}{E8590C}

\newcommand{\NetA}{0.41}
\newcommand{\NetAerr}{0.05}
\newcommand{\NetBot}{0.42}
\newcommand{\NetBoterr}{0.06}
\newcommand{\NetTop}{0.39}
\newcommand{\NetToperr}{0.05}
\newcommand{\NetN}{20}

\newcommand{\NetPeak}{0.66}
\newcommand{\NetFive}{0.15}
\newcommand{\TiA}{$-$0.10}
\newcommand{\TiAerr}{0.03}

\newcommand{\XrdPeriod}{9.8}
\newcommand{\XrrPeriod}{9.97}

\newcommand{\AfmRms}{0.19}

\newcommand{\MsAmax}{0.05}
\newcommand{\MsTmin}{15}
\newcommand{\MsTmax}{30}

\newcommand{\HalvesR}{0.94}

\newcommand{\SitePrec}{1.9}
\newcommand{\SitePrecMin}{1.5}
\newcommand{\SitePrecMax}{2.8}
\newcommand{\ReadA}{83}
\newcommand{\SqTc}{115}
\newcommand{\SqMs}{0.47}
\newcommand{\SqHc}{1.7}
\newcommand{\SqMr}{0.37}
\newcommand{\SqThinTc}{94}
\newcommand{\SqThinMs}{0.15}

\newcommand{\SqEightTc}{130}
\newcommand{\SqEightMs}{0.65}
\newcommand{\SqMsLo}{0.41}
\newcommand{\SqMsHi}{0.57}
\newcommand{\SqThinMsLo}{0.14}
\newcommand{\SqThinMsHi}{0.21}
\newcommand{\SqSq}{0.8}
\newcommand{\SqThinSq}{0.2}

\newcommand{\DftA}{3.893}

\newcommand{\DftNoTiltRuOneMag}{0.54}

\newcommand{\DftTiltSteps}{48}

\newcommand{\DftTiltRuSum}{5.36}

\newcommand{\DftFixRuOne}{4.23}

\newcommand{\DftFixRuTwo}{2.20}

\newcommand{\DftFixRuThree}{0.28}

\newcommand{\DftFixRuThreeDeg}{9.9}

\newcommand{\DftFixRuSum}{6.70}

\newcommand{\DftThickRuSum}{6.51}
\newcommand{\DftCoeffLo}{0.10}
\newcommand{\DftCoeffHi}{0.17}
\newcommand{\TiltRTLo}{3.5}
\newcommand{\TiltRTHi}{5.0}
\newcommand{\DftRTSumLo}{0.6}
\newcommand{\DftRTSumHi}{2.2}

\newcommand{\DftMsAgree}{within 0.15~pm for the Ru planes of the tilted cell and 0.31~pm without tilts, at 5 to 20~nm}

\newcommand{\DmiDelta}{0.03}
\newcommand{\DmiDeltaSem}{0.03}
\newcommand{\DmiDeltaHi}{0.09}
\newcommand{\DmiNpos}{13}
\newcommand{\DmiNfields}{20}

\newcommand{\SRO}{SrRuO$_3$}
\newcommand{\STO}{SrTiO$_3$}
\newcommand{\head}[1]{\textit{#1.}\ }

\makeatletter
\AtBeginDocument{%
  \let\frontmatter@footnote@produce
      \frontmatter@footnote@produce@footnote
}
\makeatother

\begin{document}
\title{Interfacial control of polar distortions in a ferromagnetic metal}
\author{Rahil Haria}
\affiliation{Department of Materials, Imperial College London, London, United Kingdom}
\author{Michele Shelly Conroy}
\email[Contact author: ]{mconroy@imperial.ac.uk}
\affiliation{Department of Materials, Imperial College London, London, United Kingdom}

\begin{abstract}
Interfacial structural coupling in oxide heterostructures provides a route to controlling polar symmetry breaking within a metal. Here, we grow epitaxial superlattices of metallic SrRuO$_3$ and insulating SrTiO$_3$ with varying constituent layer thicknesses, with SQUID magnetometry confirming ferromagnetic ordering at low temperatures. Atomic-resolution scanning transmission electron microscopy reveals sub-picometre Ru displacements extending approximately 2~nm into the SrRuO$_3$ layers and directed towards the centre of each layer. First-principles calculations support an interfacial structural origin for these polar distortions. By varying the relative thicknesses of the constituent layers, we show that the inward Ru displacement can be suppressed while low-temperature ferromagnetism is retained. These results demonstrate the tunability of polar distortions within a ferromagnetic metal through interfacial engineering.
\end{abstract}

\maketitle

The coexistence of metallic conductivity and broken inversion symmetry offers opportunities to explore electronic and magnetic phenomena that are not accessible in centrosymmetric metals \cite{anderson1965symmetry}. Polar metals have been experimentally identified and theoretically designed \cite{shi2013ferroelectric,kim2016polar,puggioni2014designing,benedek2016ferroelectric,bhowal2023polar}. In metallic oxide heterostructures, polar distortions can be induced through coupling to adjacent ferroelectric layers \cite{meng2019interface,cao2018artificial}, strain gradients associated with changes in octahedral tilt patterns \cite{peng2024flexoelectric}, coupling to strongly tilted layers \cite{shi2026ferromagnetic} and structural distortions in freestanding oxide membranes \cite{lun2026polarization,haria2026polar}. Understanding the structural response of a metallic oxide at an interface is also important in the context of ferroelectric capacitor dead layers \cite{junquera2003critical,stengel2006origin,stengel2009enhancement}, the polarisation direction of ferroelectric thin films \cite{yu2012interface} and band alignment in oxide heterostructures \cite{zhong2017band}.

Perovskite oxide heterostructures offer an additional degree of freedom for controlling local symmetry through the continuity of the oxygen octahedral network across interfaces. Differences in the octahedral tilt patterns of adjacent materials can result in structural distortions extending several unit cells from the interface \cite{he2010control,borisevich2010suppression,rondinelli2012control,aso2013atomic,jeong2020propagation}. In insulating oxides, gradients in the oxygen octahedral tilts can induce polar distortions through rotopolar coupling \cite{morozovska2012roto,schiaffino2017macroscopic}. A similar coupling has recently been proposed in freestanding \SRO\ membranes \cite{haria2026polar}. The ability to exploit this coupling at oxide interfaces is particularly interesting in ferromagnetic metals, where local inversion symmetry breaking can give rise to interfacial Dzyaloshinskii--Moriya interactions \cite{soumyanarayanan2016emergent,gu2019interfacial,lim2022oxygen}.

\SRO\ is a metallic ferromagnetic oxide widely used as an electrode in functional oxide heterostructures. The difference in symmetry between orthorhombic \SRO\ and cubic \STO\ at room temperature provides an opportunity to investigate the relationship between interfacial structural coupling and polar distortions within a metal. Here, we grow epitaxial \SRO/\STO\ superlattices with varying constituent layer thicknesses. Using quantitative atomic-resolution scanning transmission electron microscopy, we resolve sub-picometre Ru displacements directed towards the centre of each metallic layer and extending approximately 2~nm from the interfaces. First-principles calculations support a rotopolar coupling mechanism, and by varying the relative thicknesses of the constituent layers, we demonstrate control over the magnitude of the interfacial polar distortion.

\begin{figure*}[!t]
\includegraphics[width=\textwidth]{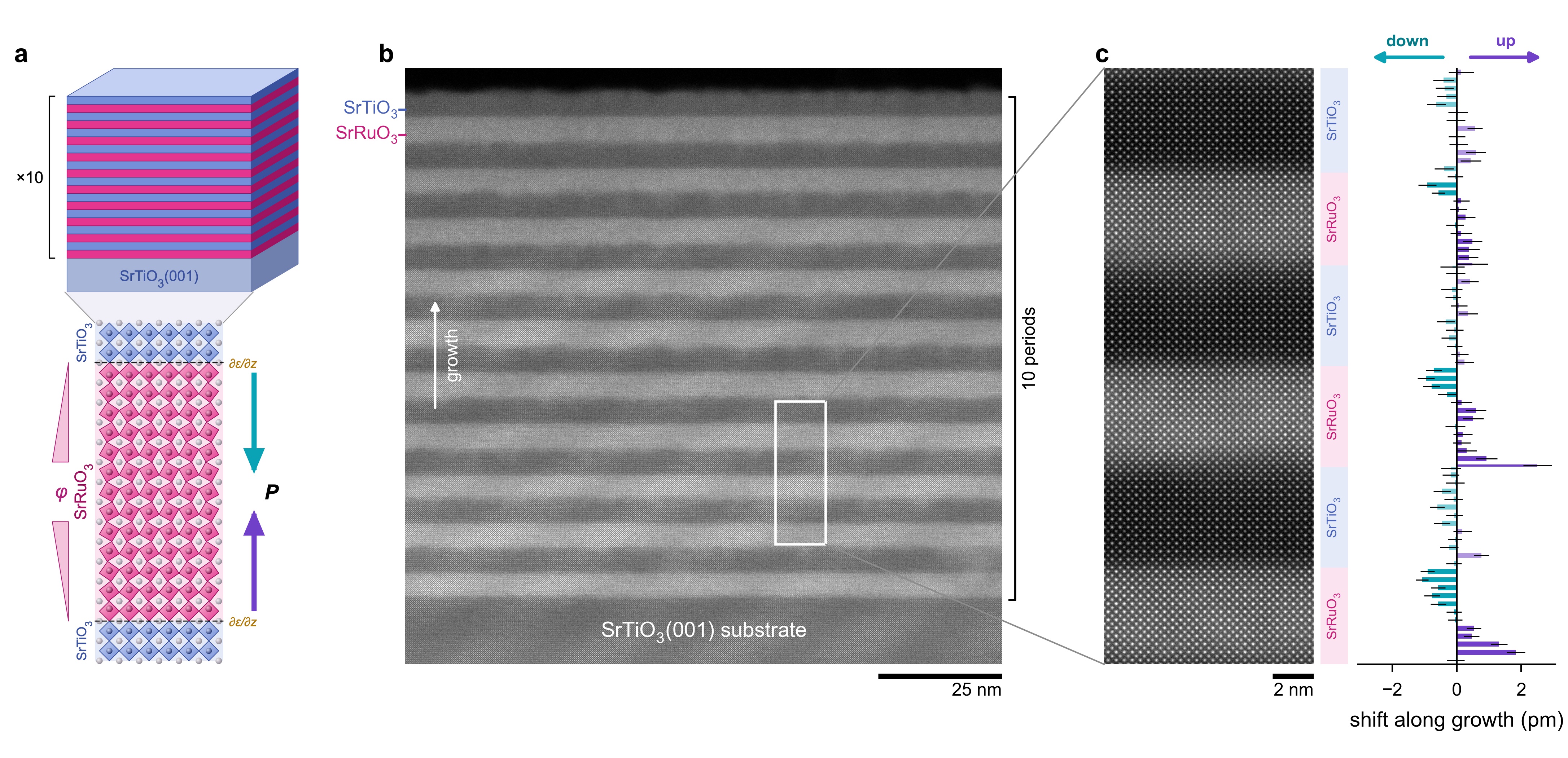}
\caption{Polar displacement in \SRO/\STO\ superlattices. (a)~The superlattice and one period in [100] projection: untilted \STO, the \SRO\ tilt $\phi$ recovering from each interface, the strain step $\partial\varepsilon/\partial z$ at each interface and the resulting inward polarisation $P$ (tilts exaggerated). (b)~ STEM HAADF image of the ten-period superlattice; the box marks the field in (c). (c)~Displacement along growth of each $B$-cation plane in that field, relative to the mean of its layer (pale, Ti; error bars, s.e.m.).}
\label{fig:hero}
\end{figure*}

\head{Sample and measurement} Epitaxial \SRO/\STO\ thin-film superlattices were grown by pulsed laser deposition on TiO$_2$-terminated \STO(001) substrates at 700~$^\circ$C. The first superlattice investigated consists of ten periods of 12 unit cells of ferromagnetic \SRO\ ($T_\mathrm{C}=\SqTc$~K) and 13 unit cells of \STO\ with both constituent layers coherently strained to the substrate(Fig.~\ref{fig:hero}a,b; Figs.~\ref{S-figs:film} and \ref{S-figs:mag}) \cite{SM}. Cross-sectional specimens were prepared by focused ion beam milling and imaged along the [100] zone axis using aberration-corrected Scanning transmission electron microscopy (STEM) in high-angle annular dark-field (HAADF) mode at 300 kV. In this projection each $B$ cation (Ru or Ti) is surrounded by four Sr columns, allowing the local polar displacement to be quantified from its position relative to the centroid of the surrounding Sr columns. Atomic column positions were determined by fitting two-dimensional Gaussians in \NetN\  STEM HAADF fields, each a registered average of 20 to 50 frames (Fig.~\ref{S-figs:meas}), to improve the precision of the displacement measurements.

\begin{figure*}[!t]
\includegraphics[width=\textwidth]{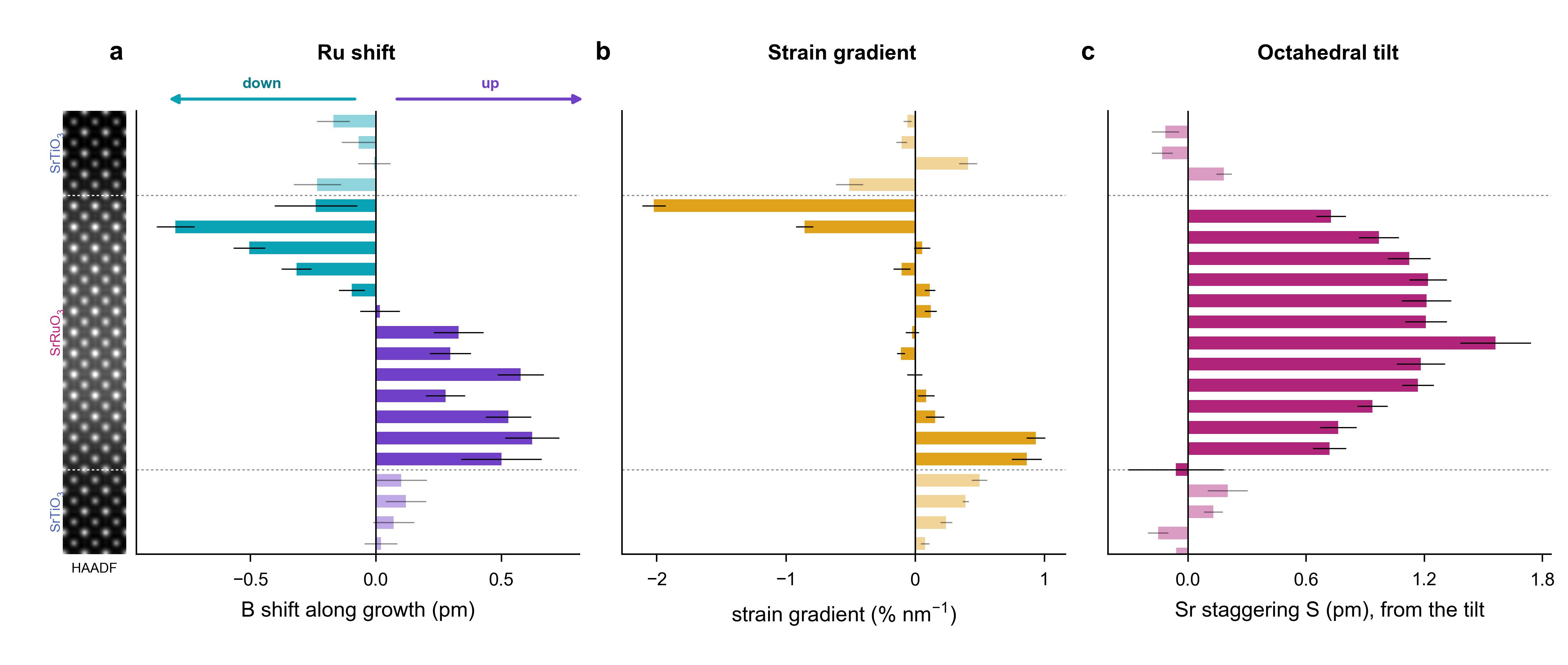}
\caption{Shift, strain gradient and tilt through the \SRO\ layer, averaged over all layers registered on their nearer interface (mean $\pm$ s.e.m. over fields; pale, \STO), beside the averaged HAADF image of one period. (a)~$B$-cation displacement along growth (54 layers). (b)~Out-of-plane strain gradient of the Sr lattice. (c)~Sr staggering $S$, a structural proxy for the octahedral tilt (33 layers); the \STO\ values indicate the noise floor.}
\label{fig:mechanism}
\end{figure*}

\head{ Interfacial polar distortions in \SRO}Within an individual field of view, the Ru planes near the lower interface of each \SRO\ layer are displaced upwards and those near the upper interface downwards, by up to 2~pm. In contrast, the Ti displacements fluctuate about zero. (Fig.~\ref{fig:hero}c). Averaging across all layers, registered with respect to their interfaces, (Fig.~\ref{fig:mechanism}a), reveals systematic displacement of the Ru columns towards the centre of each metallic layer from both interfaces. The displacement reaches a maximum of \NetPeak~pm in the second atomic plane and decreases to \NetFive~pm by the sixth plane, forming two regions of opposing polarity in a head-to-head configuration. Over the first five planes, the mean inward Ru displacement is \NetA~$\pm$~\NetAerr~pm, with a positive value in every field, compared with \TiA~$\pm$~\TiAerr~pm for Ti (Fig.~\ref{S-figs:halves}). Despite differences in the degree of intermixing at the lower and upper interfaces, both exhibit inward Ru displacements of \NetBot~$\pm$~\NetBoterr~pm and \NetTop~$\pm$~\NetToperr~pm, respectively (Fig.~\ref{S-fig:profile}).

\head{The shift is in the crystal}Referencing each layer to its own mean, and correcting mixed interface planes in proportion to their Ti content, removes the offset that specimen mistilt gives heavy and light columns without affecting the antisymmetric shift; without this correction the shift is 0.48~$\pm$~0.05~pm (Fig.~\ref{S-figs:corr}). Even and odd frames agree field by field ($r=\HalvesR$). Multislice simulations with all cations centred, analysed identically, give less than \MsAmax~pm (Fig.~\ref{S-figs:ms}), and a simulated tilt step alone displaces the Ru by at most 0.03~pm (Fig.~\ref{S-figs:tiltnull}).

\head{Flexoelectric and rotopolar contributions} The spatial extent of the Ru displacement exceeds the characteristic electrostatic screening length of \SRO, suggesting a lattice-mediated contribution to the polar distortion. Both flexoelectric and rotopolar coupling can contribute to this displacement. In a Landau expansion with polar susceptibility $\chi$, a strain gradient and a gradient of the squared tilt both enter linearly in $P$:
\begin{equation}
\begin{split}
F&=\frac{P^2}{2\chi}-f\,P\,\frac{\partial\varepsilon}{\partial z}-\frac{\eta}{2}\,P\,\frac{\partial(\phi^2)}{\partial z},\\
P&=\mu\,\frac{\partial\varepsilon}{\partial z}+\kappa\,\phi\,\frac{\partial\phi}{\partial z},
\end{split}
\label{eq:P}
\end{equation}
with $\mu=\chi f$ the flexoelectric and $\kappa=\chi\eta$ the rotopolar coefficient \cite{morozovska2012roto,schiaffino2017macroscopic}. The tilt enters squared because $+\phi$ and $-\phi$ are equivalent antiphase patterns, so both faces of a layer push inwards. Both drivers are measured on the same planes as the shift (Fig.~\ref{fig:mechanism}b,c). The out-of-plane Sr spacing changes by 1.1\% within one or two planes of each interface and remains approximately uniform within the layer. The measured strain gradient is therefore more spatially confined to the interface than the observed Ru displacement. The tilt, measured through the Sr staggering $S$ it induces by trilinear coupling \cite{benedek2013why}, recovers from the untilted \STO\ as
\begin{equation}
\phi(z)=\phi_\infty\left[1-(1-f_0)\,e^{-z/\xi}\right],
\label{eq:phi}
\end{equation}
with $\xi=2.0\pm0.5$ and $1.2\pm0.5$ Sr planes and $f_0=0.34\pm0.12$ and $0.49\pm0.10$ at the lower (intermixed) and upper interfaces.

Fitted from each interface with one free amplitude (Fig.~\ref{S-figs:fits}), the flexoelectric term reproduces only the first two planes (reduced $\chi^2$ 17.3 and 8.9). The rotopolar term, whose shape is fixed by the measured tilt, does better (5.4 and 3.9) but rises about a plane faster than the data. A polarisation has a gradient energy, so its response spreads over a correlation length $\ell$; with one $\ell=2.0$ planes (95\% interval 1.3 to 3.5) for both interfaces the rotopolar term describes the profile. Including a shared flexoelectric term does not significantly improve the fit, with a fitted coefficient of $0.03\pm0.06$~pm per \%\,nm$^{-1}$. A flexoelectric response spread over 3.6 planes provides a poorer fit but cannot be excluded on the basis of the displacement profile alone \cite{SM}. The structural relaxations and the dependence of the displacement on the constituent layer thicknesses provide further insight into the relative contributions of the two coupling mechanisms.

\begin{figure*}[!t]
\includegraphics[width=\textwidth]{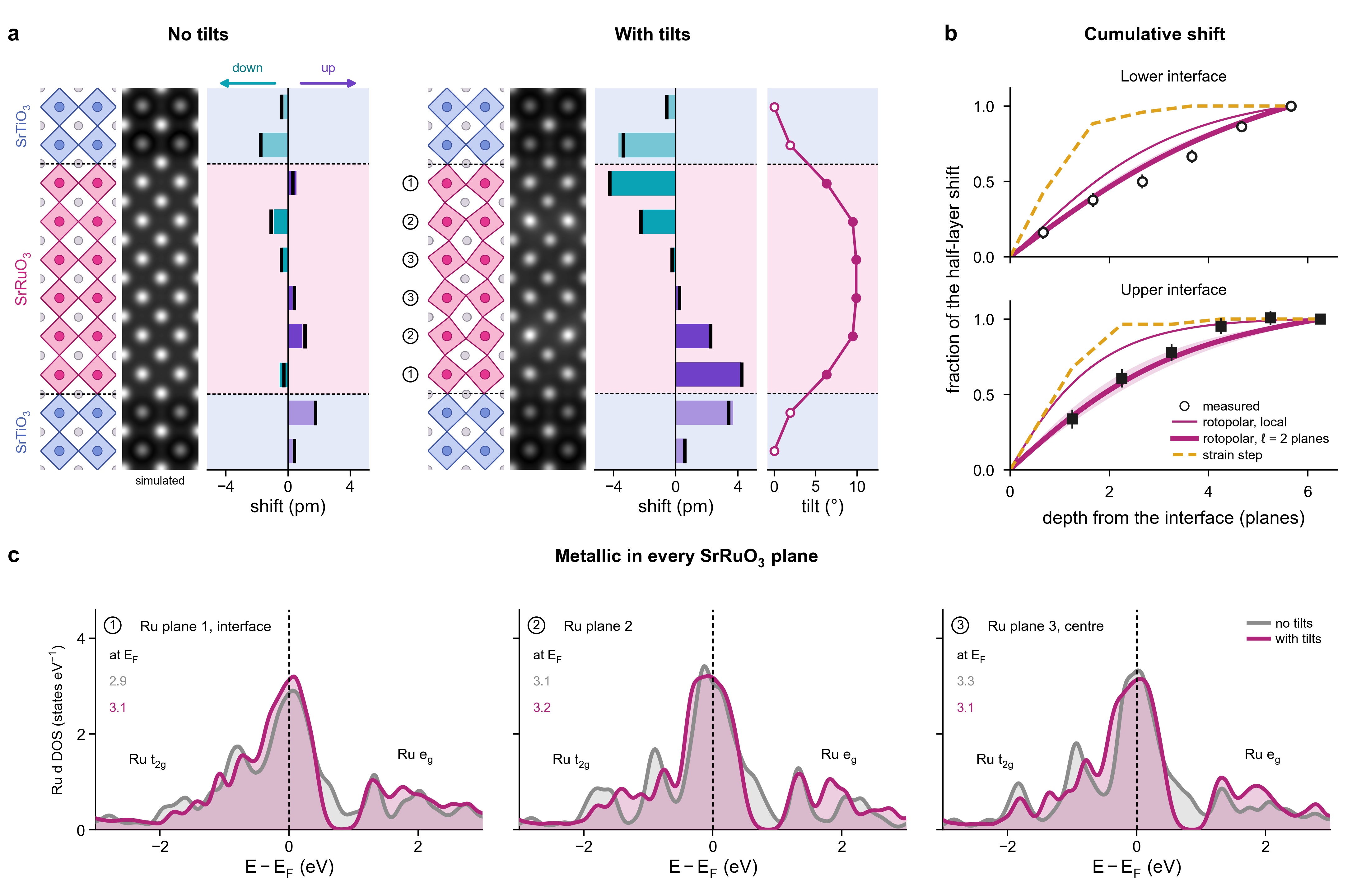}
\caption{Calculated and measured build-up of the shift. (a)~DFT relaxations of (\SRO)$_6$/(\STO)$_4$ clamped to \STO, with tilts suppressed (left) and with \SRO\ free to tilt (right): relaxed structure, simulated HAADF image, displacement along growth of each $B$ plane (bars; ticks, values recovered from the simulated image) and tilt of each plane (filled, Ru; open, Ti). (b)~Measured shift accumulated from the lower (top) and upper (bottom) interface, with the fitted interface term removed and normalised to the half-layer sum, against depth from the interface. Thin line, Eq.~(\ref{eq:sum}) with the tilt recovery measured from the staggering alone; bold line, the same with the polarisation spread over a correlation length $\ell=2$ planes (band, uncertainty of $f_0$ and $\xi$); dashed line, fitted flexoelectric response. (c)~Ru $d$ density of states of the Ru planes numbered in (a), averaged over the two faces, in the relaxed cells without (grey) and with (magenta) tilts; numbers, value at $E_F$ (states~eV$^{-1}$ per Ru). The first Ti plane has at most 0.04.}
\label{fig:dft}
\end{figure*}

\head{Influence of octahedral tilts on interfacial polar distortions} We relaxed a (\SRO)$_6$/(\STO)$_4$ superlattice clamped to \STO\ (\DftA~\AA) by density-functional theory, once with the tilts suppressed and once with the \SRO\ free to tilt and the \STO\ untilted, as in the film at room temperature (Fig.~\ref{fig:dft}a) \cite{SM}. Without tilts the interface displaces the first Ru plane outwards, by \DftNoTiltRuOneMag~pm. With tilts this reverses: the Ru moves inwards by \DftFixRuOne, \DftFixRuTwo\ and \DftFixRuThree~pm in the first three planes, over which the tilt reaches its interior value of \DftFixRuThreeDeg$^\circ$, and the shift changes sign at the layer centre, as measured. Allowing the \STO\ to tilt, or a thicker \SRO\ block, leaves this unchanged (Fig.~\ref{S-figs:dftfull}), and HAADF images simulated from the relaxed cells and analysed as the data recover the calculated shifts (\DftMsAgree; Fig.~\ref{S-figs:dftms}). The inclusion of octahedral tilts therefore reproduces the experimentally observed inward Ru displacement, highlighting the importance of octahedral connectivity in determining the interfacial polar distortion. In both cells the first Ti plane moves towards the \SRO, the conventional interface dipole on the insulating side. The polar layer remains a metal (Fig.~\ref{fig:dft}c): every Ru plane, the interface plane included, keeps a $d$ density of states at $E_F$ of 2.9 to 3.3~states~eV$^{-1}$ per Ru with or without tilts, whereas the \STO\ has almost none (at most 0.04). The tilts narrow the Ru $d$ band by about 10\% but leave the Fermi level in it, so, as in polar \SRO\ films \cite{peng2024flexoelectric}, the polar distortion coexists with metallic conduction \cite{SM}.

\head{Size and depth}Because the rotopolar term is a total derivative, its integral through the recovery depends only on the end points:
\begin{equation}
\begin{split}
\int_0^{z}P\,dz'&=\frac{\kappa}{2}\left[\phi^2(z)-\phi_0^2\right],\\
\frac{\int_0^{z}P\,dz'}{\int_0^{\infty}P\,dz'}&=\frac{\phi^2(z)-\phi_0^2}{\phi_\infty^2-\phi_0^2}.
\end{split}
\label{eq:sum}
\end{equation}
The calculated half-layer sum, scaled to the room-temperature tilt, is \DftRTSumLo\ to \DftRTSumHi~pm, compared with the measured $2.2\pm0.3$~pm. The calculated tilt recovers within one plane, too fast to test the shape. The measured tilt recovers over one to two planes, and the measured shift builds up over the same depth but trails it by about a plane (Fig.~\ref{fig:dft}b). With the correlation length determined above, Eq.~(\ref{eq:sum}) reproduces the spatial evolution of the measured displacement within experimental uncertainty at both interfaces. In contrast, the measured strain gradient is concentrated within the first one to two atomic planes, requiring a more spatially extended polar response to reproduce the observed displacement profile through flexoelectric coupling alone.

\begin{figure*}[!t]
\includegraphics[width=\textwidth]{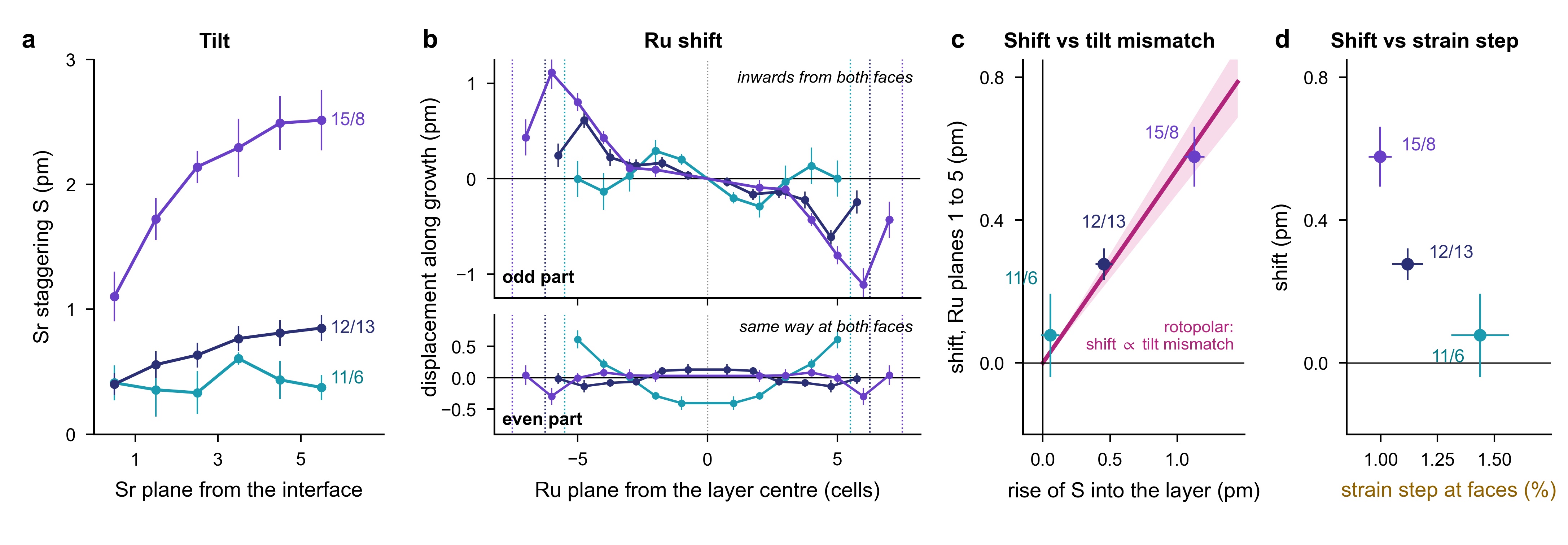}
\caption{Tuning by the tilt mismatch. Superlattices are labelled by their measured \SRO/\STO\ thicknesses in unit cells (mean $\pm$ s.e.m. over fields). (a)~Sr staggering $S$ against distance from the interface. (b)~Ru displacement across the layer (dotted lines, interfaces), separated into the parts odd (top) and even (bottom) about the layer centre. (c)~Shift over Ru planes 1--5 against the rise of $S$ into the layer, a measure of the tilt mismatch $\phi_\infty^2-\phi_0^2$; line, proportional fit through the origin (band, $\pm1$ s.e.). (d)~The same shift against the strain step at the interfaces. Each face read separately, and the strain step at each face, in Fig.~\ref{S-figs:faces}.}
\label{fig:tuning}
\end{figure*}

\head{Tuning polar distortions through layer thickness}
If the inward Ru displacement is driven by the recovery of the octahedral tilts, its magnitude should scale with the tilt mismatch $\phi_\infty^2-\phi_0^2$, as quantified by the recovery of $S$ within the \SRO\ layer. To investigate this relationship, we grew a series of superlattices with varying constituent layer thicknesses. The same displacement analysis was performed for each superlattice, accounting for the measured layer thicknesses and excluding regions containing interfacial steps using a consistent selection criterion (Fig.~\ref{fig:tuning}) \cite{SM}.

From the 12/13 to the 15/8 superlattice, the magnitude of the tilt recovery increases by a factor of two to three (Fig.~\ref{fig:tuning}a), accompanied by an increase in the mean inward Ru displacement from $0.28\pm0.04$ to $0.58\pm0.08$~pm (Fig.~\ref{fig:tuning}c). The head-to-head configuration of the polar distortions is retained (Fig.~\ref{fig:tuning}b). In contrast, in the 11/6 superlattice, there is little recovery of $S$ within the \SRO\ layers, and the inward displacement is reduced to $0.08\pm0.12$~pm. This reduction cannot be explained by the overlap of the two opposing polar regions alone, which would retain 95\% of the displacement. Across the three superlattices, the relationship between the inward Ru displacement and the tilt recovery is consistent with a linear proportionality (reduced $\chi^2=0.29$, $p=0.75$; Fig.~\ref{fig:tuning}c).

The interfacial strain step, however, does not follow the same trend. It is smallest in the 15/8 superlattice, where the inward Ru displacement is largest, and largest in the 11/6 superlattice, where the inward displacement is suppressed (Fig.~\ref{fig:tuning}d). In (111) \SRO\ films, the strain gradient is accompanied by a change in the octahedral tilt pattern, with the polar distortion disappearing when the tilt is suppressed \cite{peng2024flexoelectric}. In that system, the flexoelectric and rotopolar contributions are therefore difficult to distinguish. Here, the interfacial strain step persists across all three superlattices, while the magnitude of the inward Ru displacement follows the recovery of the octahedral tilts. These observations support rotopolar coupling as the dominant contribution to the inward polar distortion, although an additional flexoelectric contribution cannot be excluded.

The displacement component that is even about the layer centre, corresponding to displacements in the same direction at both interfaces, is zero within experimental uncertainty in the 12/13 and 15/8 superlattices. In the 11/6 superlattice, however, this component is $0.61\pm0.14$~pm, the origin of which remains unresolved \cite{SM}. As $S$ is only visible in domains where $c_o$ is normal to the electron beam, the measured recovery of $S$ provides a lower bound on the octahedral tilt recovery, whereas the Ru displacements can be measured in all domain orientations \cite{SM}.

\head{Conclusions and implications}
Our results demonstrate that interfacial structural coupling provides a route to inducing and controlling polar distortions within a metallic oxide, without requiring an adjacent polar material. Sub-picometre Ru displacements extending approximately 2~nm into the metal are observed at the \SRO/\STO\ interfaces. The spatial evolution of these displacements, their dependence on the constituent layer thicknesses and the first-principles calculations support a rotopolar coupling mechanism associated with the recovery of the oxygen octahedral tilts. This structural contribution to the interface dipole is neglected in conventional dead-layer and depolarising-field models that treat the electrode as structurally rigid. By varying the constituent layer thicknesses, we demonstrate that the magnitude of the inward polar displacement can be controlled through the superlattice architecture.

The ability to engineer local inversion symmetry breaking within a ferromagnetic metal has implications for controlling interfacial magnetic interactions. In the thicker \SRO\ layers, inversion symmetry is locally broken in opposite senses at the two interfaces; by Eq.~(\ref{eq:sum}) only the difference in $f_0^2$ survives, and here the two contributions nearly cancel (\DmiDelta~$\pm$~\DmiDeltaSem~pm). If the even displacement component observed in the 11/6 superlattice is intrinsic, suppressing the recovery of the octahedral tilts may provide a route to breaking inversion symmetry across the metallic layer as a whole. This could provide the net asymmetry required for a non-cancelling interfacial Dzyaloshinskii--Moriya interaction in nominally symmetric \SRO/\STO\ superlattices, where topological-Hall-like signals have been reported in thin layers \cite{cho2021tailoring}.

The 11/6 superlattice retains ferromagnetic ordering, although with a reduced transition temperature of \SqThinTc~K compared with \SqTc~K and approximately one third of the magnetic moment per Ru (Fig.~\ref{S-figs:mag}). The origin of this reduction remains an open question \cite{SM}. Low-temperature Hall measurements combined with Lorentz imaging of superlattices with layer thicknesses on either side of the tilt-recovery threshold could establish whether the engineered structural asymmetry stabilises chiral magnetic textures \cite{matsuno2016interface,kimbell2022challenges,malsch2020correlating}.

Oxygen octahedral connectivity therefore provides a structural degree of freedom for engineering polar distortions within metallic perovskites (Fig.~\ref{S-fig:design}). Controlling the interfacial tilt mismatch and the spatial recovery of the octahedral tilts through heterostructure design enables control over the magnitude, spatial extent and symmetry of polar distortions within a metal.

\section{acknowledgments}
\begin{acknowledgments}

This work was supported by the EPSRC Cryo-Enabled Multi-microscopy for Nanoscale Analysis in the Engineering and Physical Sciences (EP/V007661/1). R.H.\ acknowledges funding from the EPSRC Centre for Doctoral Training in the Advanced Characterisation of Materials (EP/S023259/1) and thanks Cameca Ltd.\ for co-funding the PhD. M.S.C.\ acknowledges funding from the ERC Consolidator Grant DISCO (101171966), a Royal Society Tata University Research Fellowship (URF\textbackslash R1\textbackslash 201318) and a Royal Society Enhancement Award (RF\textbackslash ERE\textbackslash 210200EM1).

M.S.C.\ prepared the FIB lamellae, acquired the STEM and energy-dispersive X-ray data together with R.H., and supervised the project. R.H.\ grew the films and characterised them by X-ray diffraction and atomic force microscopy, analysed the STEM data, performed the calculations and proposed the mechanism. Both authors wrote the manuscript and approved its final version.


\end{acknowledgments}

\clearpage
\onecolumngrid
\setcounter{figure}{0}
\setcounter{equation}{0}
\setcounter{table}{0}
\renewcommand{\thefigure}{S\arabic{figure}}
\renewcommand{\theequation}{S\arabic{equation}}
\renewcommand{\thetable}{S\arabic{table}}

\begin{center}
{\large\bfseries Supplemental Material for\\[2pt] ``Interfacial control of polar distortions in a ferromagnetic metal''}\\[6pt]
Rahil Haria and Michele Shelly Conroy\\
{\small Department of Materials, Imperial College London, London, United Kingdom}
\end{center}
\section*{Materials and Methods}
\paragraph{Growth.} Superlattices of ten \SRO/\STO\ periods were grown by Neocera pulsed laser deposition at 700~$^\circ$C and about 1.0~J~cm$^{-2}$ on TiO$_2$-terminated \STO(001) (Shinkosha), starting with \SRO. \SRO\ was grown in 65~mTorr O$_2$ and \STO\ in 75~mTorr (50~mTorr for the 11/6 superlattice), and each film was cooled in the \STO\ pressure. Superlattices are named by their \SRO/\STO\ thicknesses in unit cells as counted in Scanning transmission electron microscopy (STEM) in high-angle annular dark-field (HAADF) mode.

\begin{figure}[!htbp]
	\centering
	\includegraphics[width=1.0\textwidth]{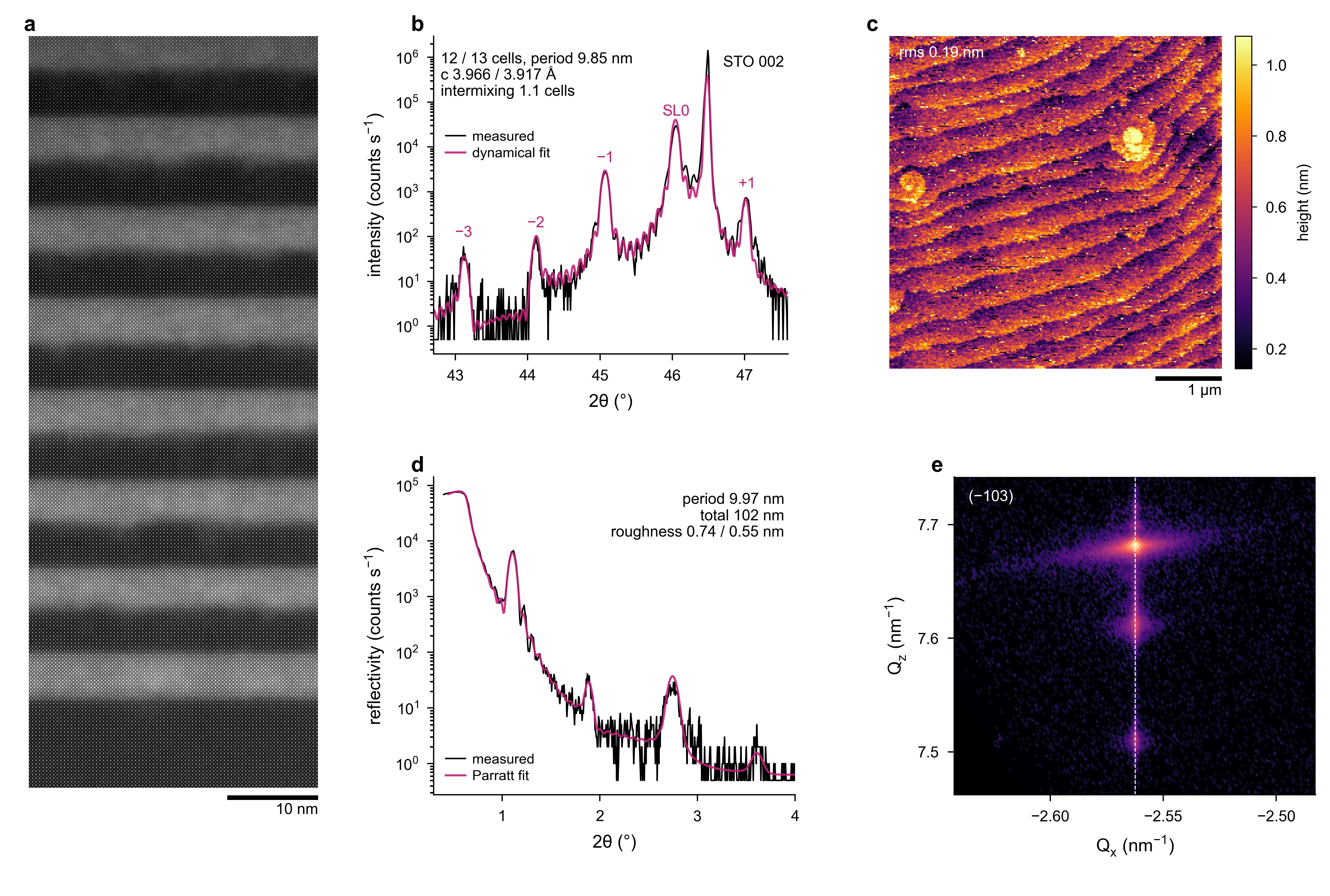}
	\caption{\textbf{Structure of the superlattice.} (\textbf{a})~STEM HAADF cross-section of the whole film; bright bands are \SRO. (\textbf{b})~X-ray diffraction about \STO\ 002 with a dynamical fit: satellites to third order give a period of \XrdPeriod~nm. (\textbf{c})~Atomic force micrograph: terraced surface, rms roughness \AfmRms~nm. (\textbf{d})~X-ray reflectivity with a Parratt fit; period \XrrPeriod~nm. (\textbf{e})~Reciprocal-space map about \STO\ ($\bar{1}$03): film and substrate share $Q_x$ (dashed), so the film is coherently strained.}
	\label{S-figs:film}
\end{figure}

\begin{figure}[!htbp]
	\centering
	\includegraphics[width=1.0\textwidth]{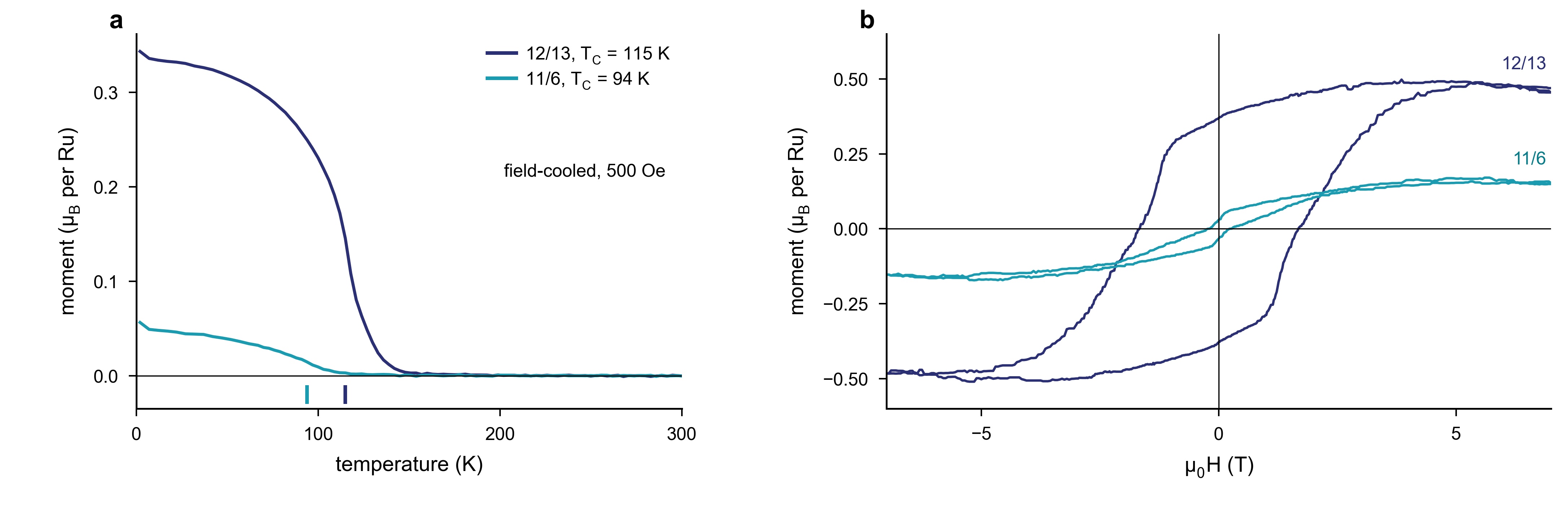}
	\caption{\textbf{Magnetism.} In-plane SQUID magnetometry of the 12/13 and 11/6 superlattices per Ru atom, substrate background removed. (\textbf{a})~Moment against temperature, field-cooled and measured in 500~Oe; ticks mark $T_\mathrm{C}=\SqTc$ and \SqThinTc~K, the steepest fall of the field-cooled curve. (\textbf{b})~Hysteresis at 10~K, with a seven-point running median to remove single-point spikes. 12/13: saturation \SqMs~$\mu_B$ and remanence \SqMr~$\mu_B$ per Ru, coercive field \SqHc~T. 11/6: saturation \SqThinMs~$\mu_B$ per Ru.}
	\label{S-figs:mag}
\end{figure}

\paragraph{Structure and magnetism.} X-ray diffraction, reflectivity and a reciprocal-space map about \STO\ ($\bar{1}$03) were measured on a Malvern Panalytical Empyrean (Cu~K$\alpha_1$, Ge monochromator); the film is coherently strained, with satellites to third order and a terraced surface (rms \AfmRms~nm by AFM; fig.~\ref{S-figs:film}). The magnetisation was measured in plane in a Quantum Design MPMS3 SQUID magnetometer, field-cooled in 500~Oe and as a loop at 10~K to $\pm$7~T, with the substrate background removed from the high-field tails (fig.~\ref{S-figs:mag}).

\paragraph{Magnetism of the 12/13 and 11/6 superlattices.} Both were measured with the same protocol; the moment per Ru uses the nominal area ($2.5\times2.5$~mm$^2$), ten periods and 12 and 11 \SRO\ cells. The 11/6 superlattice orders at \SqThinTc~K instead of \SqTc~K and saturates at \SqThinMs\ instead of \SqMs~$\mu_B$ per Ru (fig.~\ref{S-figs:mag}). With the background taken as linear above 3 to 6~T these span \SqThinMsLo\ to \SqThinMsHi\ and \SqMsLo\ to \SqMsHi~$\mu_B$, but their ratio stays near one third, and the remanence falls from \SqSq\ to \SqThinSq\ of saturation. The 15/8 superlattice orders at \SqEightTc~K with \SqEightMs~$\mu_B$ per Ru. Layer thickness alone is unlikely to explain the reduction, since 6-cell \SRO\ layers on 9-cell \STO\ are reported to order at 132~K \cite{bern2013magnetotransport}; the lower oxygen pressure of the 11/6 growth may change the stoichiometry or intermixing, and an easy axis turned out of plane would lower the in-plane remanence but not by itself $T_\mathrm{C}$.

\paragraph{X-ray modelling.} The 002 scan was fitted by a dynamical (Darwin) calculation with the film clamped in plane and the $B$-site intermixing graded over each interface, and the reflectivity by Parratt recursion with the same stack. For the 12/13 superlattice they give $c=3.966\pm0.001$~\AA\ (\SRO) and $3.917\pm0.001$~\AA\ (\STO), a period of $9.85\pm0.01$~nm, layers of 12.1 and 13.2 cells and an intermixing width of $1.1\pm0.1$ cells. STEM counts 13 Ru-containing planes per layer because the first, at the intermixed lower interface, is about half Ti.

\begin{figure}[!htbp]
	\centering
	\includegraphics[width=1.0\textwidth]{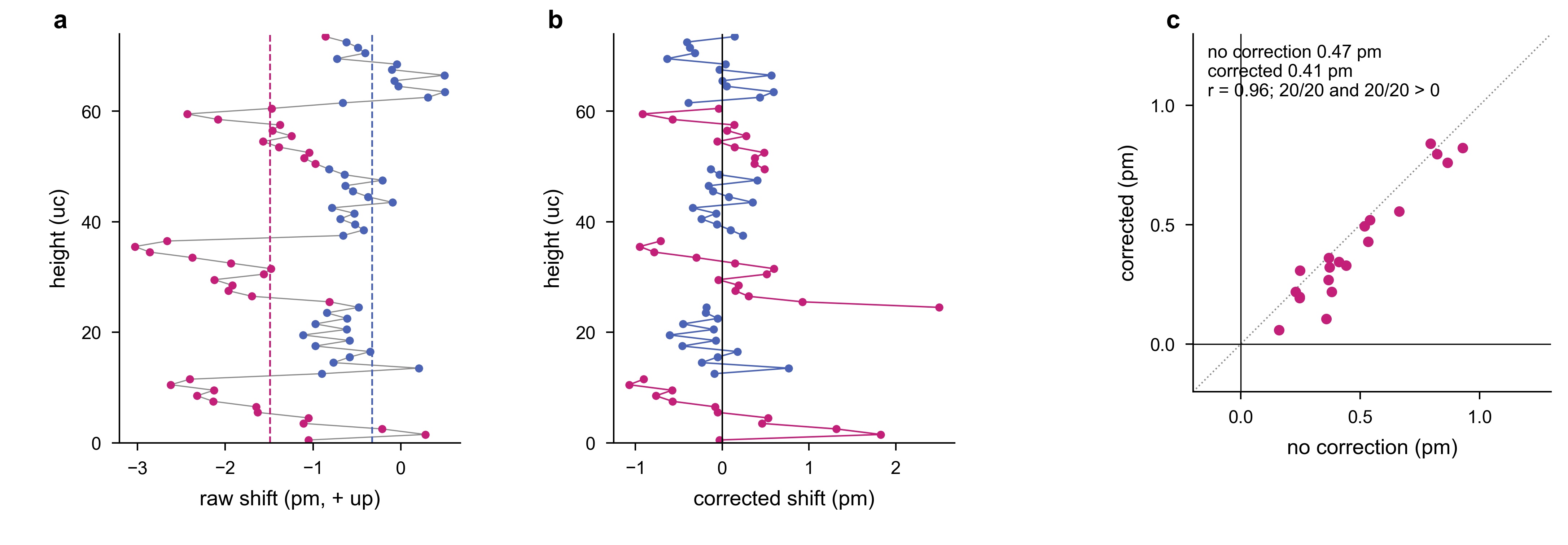}
	\caption{\textbf{Corrections.} (\textbf{a})~Raw plane-averaged displacement in the field of Fig.~\ref{fig:hero}c: specimen mistilt offsets Ru and Ti differently (dashed, medians). (\textbf{b})~The same planes after removing a linear trend and referencing each layer to its mean. (\textbf{c})~Ru shift (planes 1--5) of each field without and with the corrections; dotted, equality.}
	\label{S-figs:corr}
\end{figure}

\begin{figure}[!htbp]
	\centering
	\includegraphics[width=1.0\textwidth]{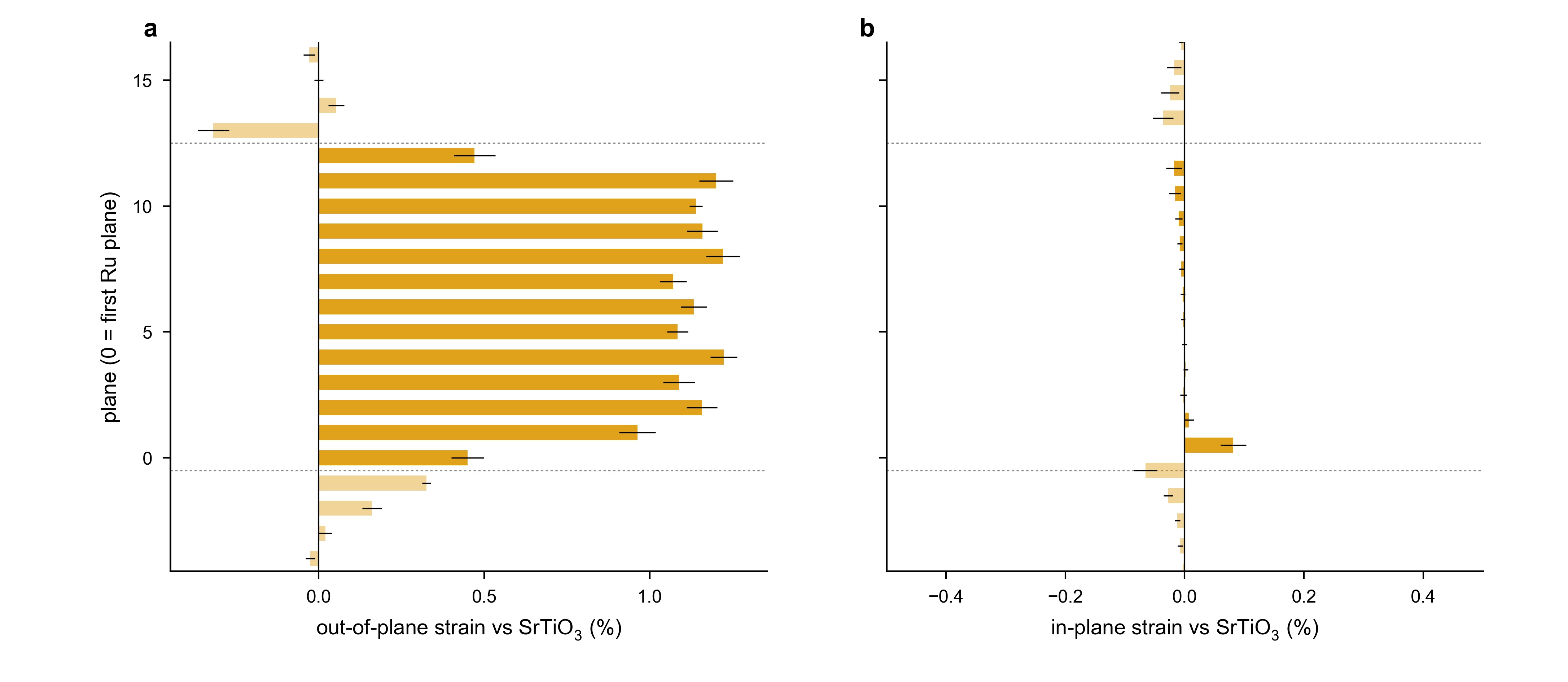}
	\caption{\textbf{Strain through the layer}, averaged as Fig.~\ref{fig:mechanism} (mean $\pm$ s.e.m.; pale, \STO; dashed, interfaces). (\textbf{a})~Out-of-plane strain of the Sr lattice relative to \STO: a step at each interface, uniform inside. (\textbf{b})~In-plane strain: zero throughout.}
	\label{S-figs:strain}
\end{figure}

\paragraph{STEM and displacements.} Cross-sectional TEM lamellae were prepared using a Thermo Fisher Scientific Scios dual-beam focused ion beam (FIB) system. Milling was performed at 30~kV, followed by low-voltage polishing at 5~kV and 2~kV to minimise ion-beam-induced damage. Cross-sections along [100] were imaged by STEM HAADF on a Thermo Fisher Spectra 300 (300~kV, 24~mrad convergence, 64--200~mrad detector) as stacks of 20 to 50 frames at 2.25 to 4.5~Mx (the staggering only at 2.25 and 3.2~Mx), registered using every frame. The HAADF channel recorded alongside differential phase contrast is not used: in the 15/8 superlattice its shift lies below that of ordinary HAADF fields at the same magnification, a common offset of that acquisition mode. Columns were fitted with two-dimensional Gaussians after subtracting fitted neighbours, and the $B$ displacement is the offset of each $B$ column from the centroid of its four Sr neighbours, along growth. Specimen mistilt displaces Ti and Ru columns by different amounts; each field's offset $\Delta$ between its \STO\ and \SRO\ layers is taken from the detrend fit, and each column is corrected by $(x-x_\mathrm{pure})\Delta$, with $x$ its Ti fraction from its brightness (calibrated on the interior planes of the field) and $x_\mathrm{pure}=0$ in \SRO\ and 1 in \STO; nothing is fitted to the displacements. Plane means are then referenced to the mean of their layer, which removes the remaining uniform offsets; the shift towards the centre, $A=(\text{bottom}+\text{top})/2$, is independent of this choice. A linear trend with height across each field is removed (fig.~\ref{S-figs:corr}). The out-of-plane and in-plane strain are read plane by plane from the Sr lattice, relative to the \STO\ layers (fig.~\ref{S-figs:strain}). Fields whose offset $\Delta$ exceeds 5~pm, beyond the range where this linear correction holds, are excluded; of all 45 fields of the three superlattices this removes one, of the 12/13 superlattice ($\Delta=12.7$~pm; all others below 4.7~pm). Statistics are over fields; layer-averaged profiles carry an s.e.m. clustered by field.

\paragraph{Precision.} The precision of a single $B$-site displacement, from the even and odd frames, is \SitePrec~pm (median; \SitePrecMin\ to \SitePrecMax~pm). Over the first five planes of a field (about 2000 sites) this leaves 0.03 to 0.04~pm, whereas field values scatter by 0.24~pm, so the uncertainty is set by variation between fields.

\paragraph{Tilt from the staggering.} In orthorhombic \SRO\ the antipolar Sr displacement is induced by the antiphase and in-phase tilts through a trilinear coupling, $S\propto Q_R Q_M$ \cite{benedek2013why}. If both tilts recover together, $\phi\propto\sqrt{S}$; if only one does, $\phi\propto S$. Both limits give the same ranking of the fits (rotopolar reduced $\chi^2$ 5.4 and 3.9 with $\phi\propto S$, 8.3 and 4.9 with $\phi\propto\sqrt{S}$, against 17.3 and 8.9 for the flexoelectric term). From the staggering alone the recovery is $f_0=0.34\pm0.12$, $\xi=2.0\pm0.5$ planes at the lower and $0.49\pm0.10$, $1.2\pm0.5$ planes at the upper interface; these are the values of the main text and of Fig.~\ref{fig:dft}b. They are used unchanged in every fit to the shift, which therefore carries no information from the shift itself.

\paragraph{Visibility of the staggering.} In $Pbnm$ \SRO\ the antipolar Sr displacement lies in the $a_ob_o$ plane and changes sign between successive SrO planes along $c_o$. A [100] column therefore shows it only in domains whose $c_o$ is normal to the beam; where $c_o$ lies along the beam, the displacements cancel within each column and $S$ vanishes although both tilts are present. The Ru displacement along growth is visible in every domain. $S$ therefore measures the tilt weighted by the share of the lamella in the visible domains, which can differ from lamella to lamella. The interior staggering power of the \SRO\ layers (planes at least three from either face, median over fields) is 4.9~pm$^2$ in the 15/8, 0.86 in the 12/13 and 0.30~pm$^2$ in the 11/6 superlattice (mean over interior lines of each field), against 0.21~pm$^2$ for the 90th percentile of \STO\ layers; the 11/6 layers exceed this floor in 42\% of layers. A spread of this size between 11- to 15-cell layers is not expected from the tilt alone, so a missing rise of $S$ in one lamella does not by itself show an untilted layer, and the tilt mismatch of different superlattices (Fig.~\ref{fig:tuning}c) carries an unknown factor for the visible share. The shift, which does not depend on the domain, is unaffected. The tilt can be measured independently of the domain from the half-order reflections in nanobeam or four-dimensional STEM diffraction (the in-phase tilt gives $\tfrac12(0kl)$ reflections when $c_o$ lies along the beam), by imaging the oxygen columns (iDPC or ABF), or in a lamella cut along [110], and the domain populations of the whole film from half-order X-ray reflections. These tests were not made here.

\begin{figure}[!htbp]
	\centering
	\includegraphics[width=1.0\textwidth]{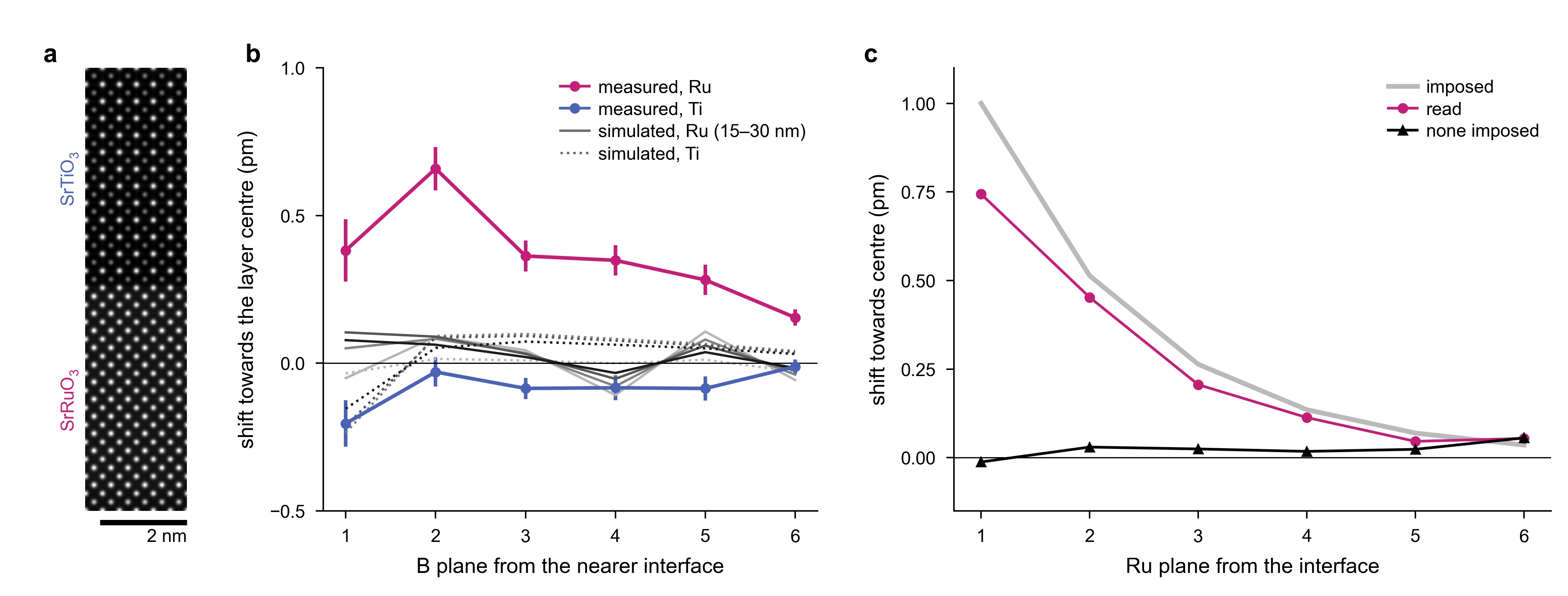}
	\caption{\textbf{Multislice simulation.} (\textbf{a})~Simulated HAADF image of one period with all cations centred (20~nm). (\textbf{b})~The simulated images analysed as the data (grey; solid, Ru; dotted, Ti; \MsTmin--\MsTmax~nm) compared with the measurement; only the first Ti plane shows an apparent shift ($-0.13$~pm simulated, $-0.20\pm0.08$~pm measured). (\textbf{c})~An inward shift imposed on a model image is recovered at \ReadA\% of its size; with none imposed the read-out is zero.}
	\label{S-figs:ms}
\end{figure}

\begin{figure}[!htbp]
	\centering
	\includegraphics[width=1.0\textwidth]{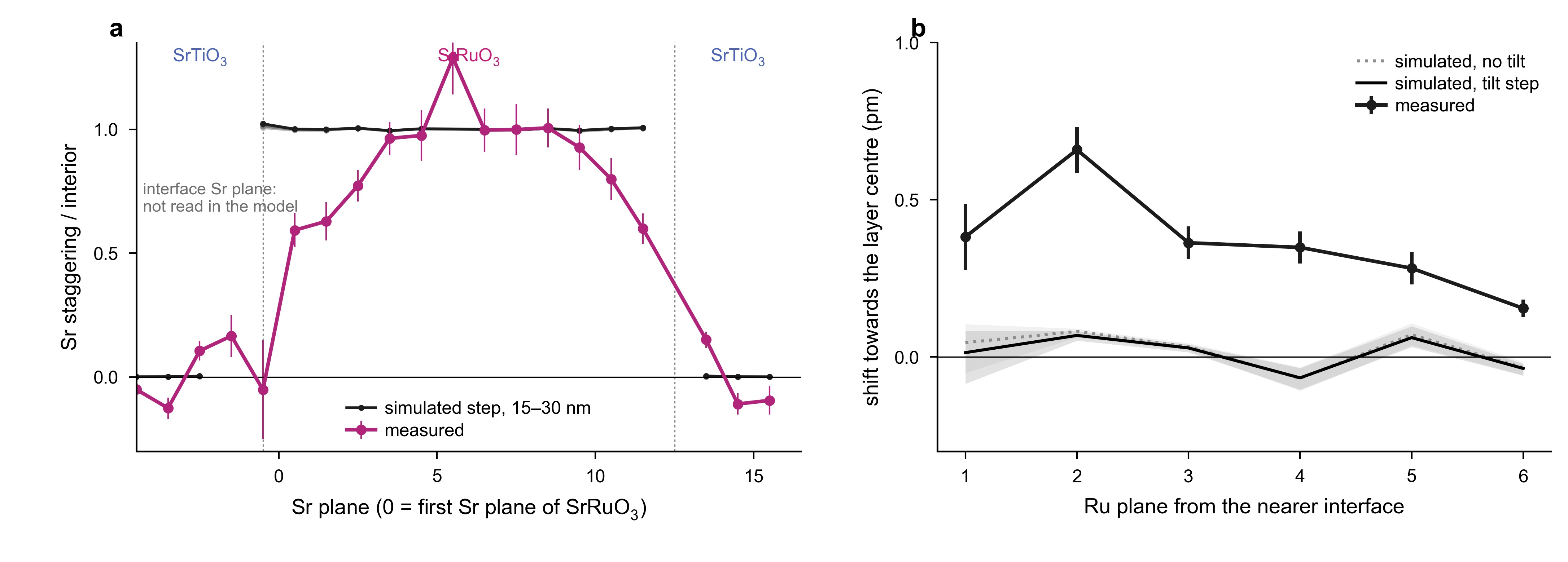}
	\caption{\textbf{A tilt step alone produces no shift.} Multislice simulation of the superlattice with every \SRO\ octahedron tilted (Sr staggering 3~pm), every \STO\ octahedron untilted and all $B$ cations centred (15--30~nm). (\textbf{a})~Sr staggering relative to the layer interior: the simulated step is read as a step, whereas the measured staggering rises over several planes. (\textbf{b})~Shift towards the layer centre with and without the tilt step, compared with the measurement.}
	\label{S-figs:tiltnull}
\end{figure}

\paragraph{Multislice simulation.} abTEM \cite{madsen2021abtem} simulations of one period with the measured $c$-axis profile, a 50/50 Ru/Ti lower-interface plane and all cations centred (300~kV, 24.04~mrad, 63.6--200~mrad, static lattice) were rendered at the experimental sampling and analysed with the same code (fig.~\ref{S-figs:ms}). A second simulation adds a sharp tilt step (fig.~\ref{S-figs:tiltnull}). Poisson noise at the measured precision adds no bias.

\begin{figure}[!htbp]
	\centering
	\includegraphics[width=0.728\textwidth]{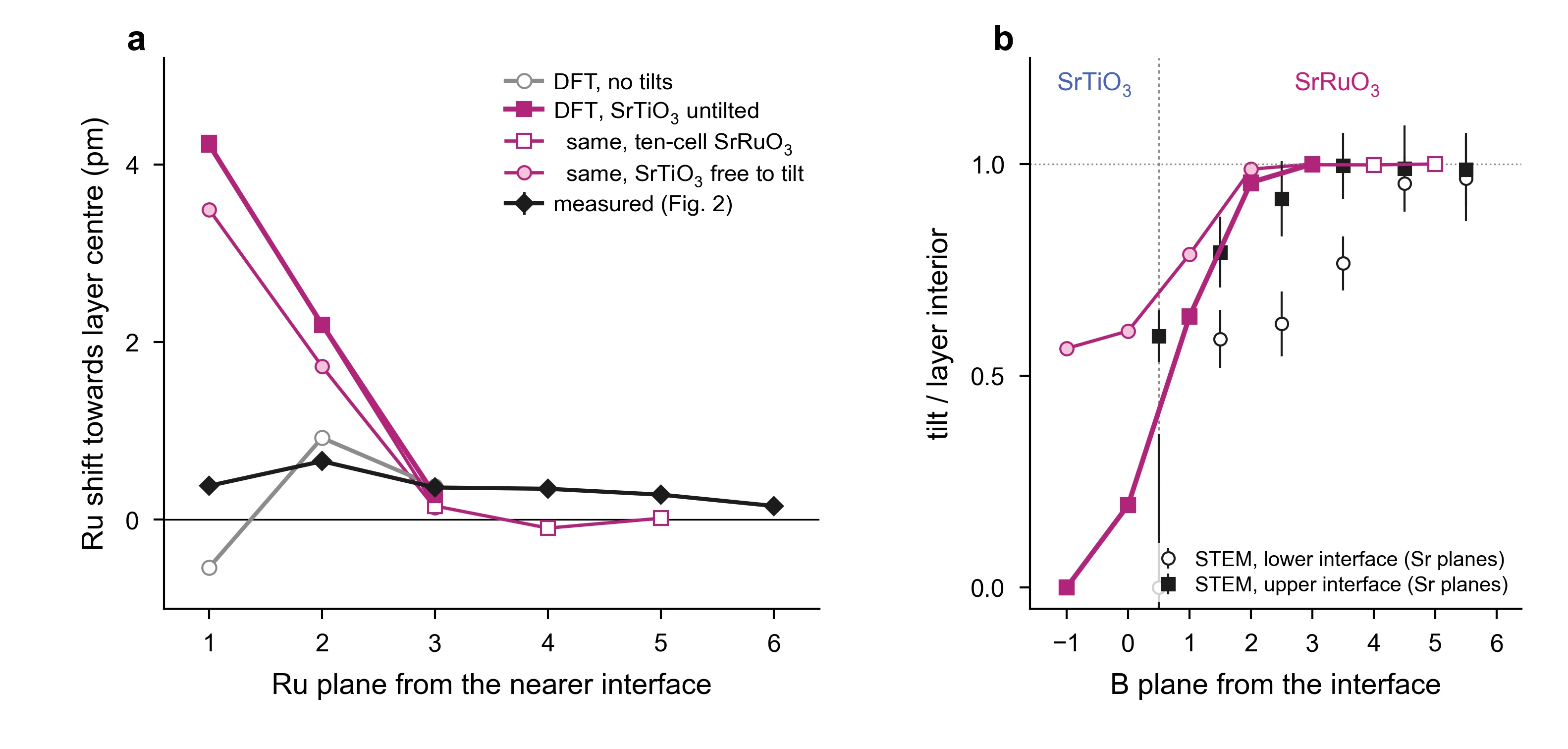}
	\caption{\textbf{Calculation and measurement in absolute units.} Relaxations with no tilts (grey) and with tilts (magenta): \STO\ held untilted with six-cell (filled squares) and ten-cell (open squares) \SRO\ blocks, and all octahedra free to tilt (circles). (\textbf{a})~Calculated and measured (black) Ru shift on one scale. Every tilted relaxation moves the first two Ru planes inwards; without tilts the first plane moves outwards. The measured shift is smaller and spread over more planes. (\textbf{b})~Tilt relative to the layer centre through the interface, with the measured tilt ($\phi\propto S$).}
	\label{S-figs:dftfull}
\end{figure}

\begin{figure}[!htbp]
	\centering
	\includegraphics[width=0.815\textwidth]{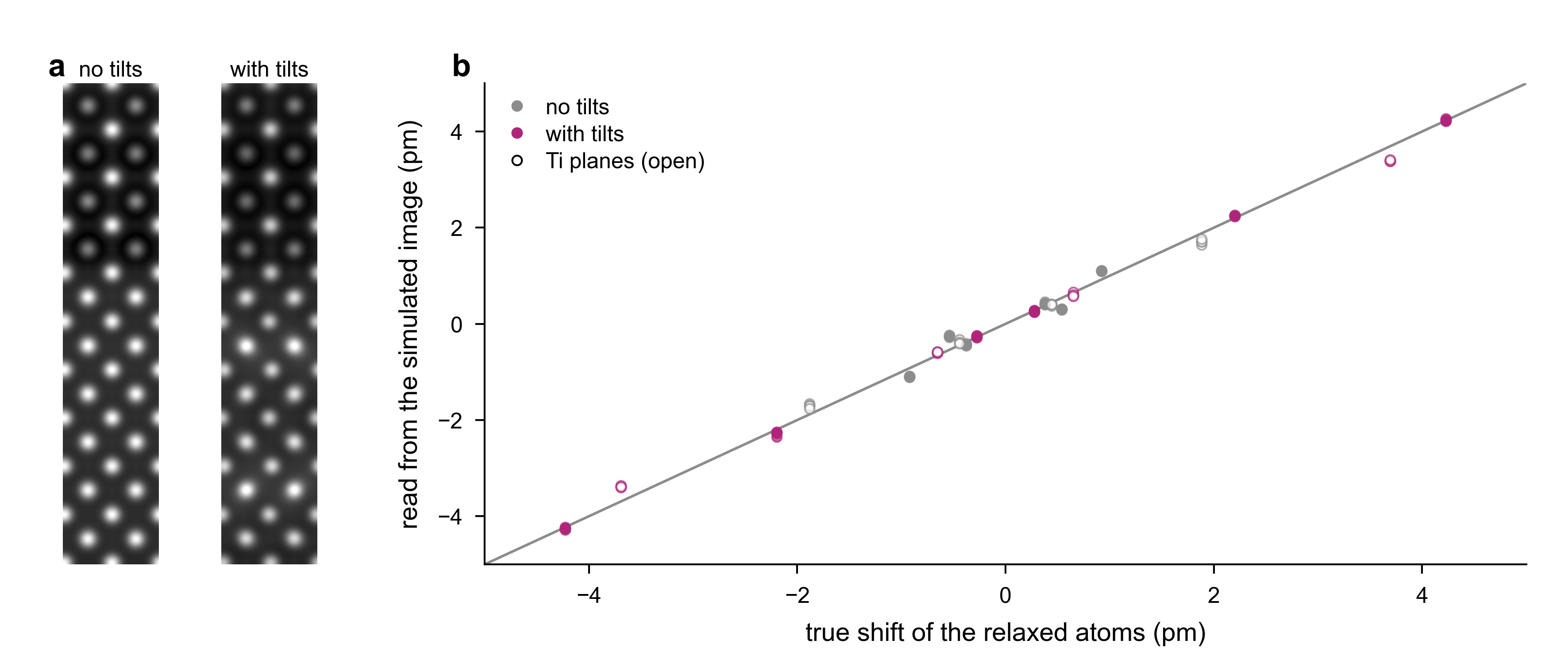}
	\caption{\textbf{Simulated images of the relaxed cells.} (\textbf{a})~HAADF images (20~nm) of the 6/4 cells without and with tilts. (\textbf{b})~$B$ shift read from the images against the true shift of the relaxed atoms, at 5--20~nm (filled, Ru; open, Ti).}
	\label{S-figs:dftms}
\end{figure}

\paragraph{First principles.} Quantum ESPRESSO 7.3.1 \cite{giannozzi2009quantum}, PBEsol \cite{perdew2008restoring}, GBRV ultrasoft pseudopotentials \cite{garrity2014pseudopotentials}, 40/320~Ry cutoffs and 0.02~Ry Marzari--Vanderbilt smearing \cite{marzari1999thermal}, without spin polarisation (the STEM is above $T_C$). The in-plane lattice parameter is that of cubic \STO, \DftA~\AA. The (\SRO)$_6$/(\STO)$_4$ stack has RuO$_2$--SrO--TiO$_2$ interfaces, in a $1\times1$ cell (50 atoms, $8\times8\times1$ $k$-points) in which tilts are suppressed and a $\sqrt2\times\sqrt2$ cell (100 atoms, $6\times6\times1$) started with $a^-a^-c^+$ tilts in the \SRO. Atoms and the cell length along growth were relaxed to forces below $2\times10^{-4}$~Ry~bohr$^{-1}$ and stress below 0.5~kbar. The tilted cell reached these criteria after \DftTiltSteps\ steps with the energy still changing by $10^{-6}$~Ry per step. The $B$ displacement is taken from the centroid of its eight nearest Sr and the tilt from the apical $B$--O bonds. In a third cell the \STO\ is held untilted (TiO$_2$ and inner SrO planes fixed in plane); with six- and ten-cell \SRO\ blocks the profile is the same (half-layer sums \DftFixRuSum\ and \DftThickRuSum~pm; fig.~\ref{S-figs:dftfull}). Simulated HAADF images of the relaxed cells (re-cut to pseudocubic axes, 20~nm, experimental optics) were analysed as the data and return the calculated shifts, \DftMsAgree\ (fig.~\ref{S-figs:dftms}). The layer-resolved density of states (Fig.~\ref{fig:dft}c) is from a self-consistent run on each of the two relaxed cells of Fig.~\ref{fig:dft}a projected onto atomic orbitals (projwfc, 0.01~Ry Gaussian broadening), averaged over the $B$ atoms of a plane and over the two faces. The Ru $d$ density at $E_F$ is 2.9 to 3.3~states~eV$^{-1}$ per Ru in every plane in both cells, and that of Ti at most 0.04. The tilts narrow the occupied Ru $d$ band (second moment from $E_F-3$ to $E_F+1$~eV) from 0.81 to 0.72~eV, by about 10\%; the changes at $E_F$ (up to 10\%) are within the accuracy of the smearing, and the non-spin-polarised calculation says nothing about $T_C$.

\paragraph{Size of the calculated shift.} In all tilted cells the Ru shift follows $\phi\,\partial\phi/\partial z$ with one coefficient, $c\approx\DftCoeffLo$ to \DftCoeffHi~pm\,deg$^{-2}$, so the half-layer sum $c(\phi_\infty^2-\phi_0^2)/2$ is independent of the recovery rate. The calculated sum, \DftTiltRuSum\ to \DftFixRuSum~pm, exceeds the measured $2.2\pm0.3$~pm because PBEsol overstates the tilt (10.1$^\circ$ against 9.0$^\circ$ in bulk \cite{masys2016crystalline}), the calculation is at zero temperature, and thin \SRO\ layers are less tilted than bulk \cite{zhang2022thickness,jeong2020propagation}. For the room-temperature tilt of these layers, \TiltRTLo\ to \TiltRTHi$^\circ$ from the staggering, the same coefficient gives \DftRTSumLo\ to \DftRTSumHi~pm.

\paragraph{Profile fits.} Each fit includes an interface term with the shape of the untilted relaxation (first Ru plane out by 0.54~pm, the next two in by 0.92 and 0.38~pm) and a free size. It is needed at the abrupt upper interface (0.43 of the calculated size) and small at the intermixed lower one (0.05). The flexoelectric term alone fits worst under every plane selection: excluding planes below 75\% Ru, starting at the second plane, or omitting the interface term. Fitted to both interfaces at once with one shared flexoelectric coefficient, that coefficient comes out at $-0.25\pm0.09$~pm per \%\,nm$^{-1}$ with a local response ($F$-test $p=0.25$), standing in for the missing spread of the polarisation; with the correlation length below it is $0.03\pm0.06$~pm per \%\,nm$^{-1}$, consistent with zero ($p=0.73$), and the strain gradient contributes at most about 0.3~pm to the first plane and less beyond (95\%). For the build-up of Fig.~\ref{fig:dft}b, a $\chi^2$ with the full covariance of the running sums and of $(f_0,\xi)$ gives $p=0.01$ and 0.21 at the lower and upper interfaces for the local response, and $p=0.07$ and 0.46 with the correlation length $\ell$ below. Restricted to the flat regions used for the layer series (20 fields), the half-layer sums are 1.4 and 1.5~pm, against 2.4 and 1.9~pm over all lines. There the local rotopolar response already describes the profile (reduced $\chi^2$ 1.9 and 2.1; build-up $p=0.34$ and 0.74), so part of the spreading over all lines comes from interface steps; the flexoelectric fit improves to 4.0 and 3.6, so with flat regions alone the profile discriminates less strongly between the two couplings. The relaxations and the layer series do not depend on this choice.

\paragraph{Polar stiffness.} A polarisation has a gradient energy, so its response to a source spreads over a correlation length $\ell$ (kernel $e^{-|\Delta z|/\ell}$, with images at the interface and the layer centre), fitted to the twelve planes of both interfaces with a size and an interface term at each. With the tilt recovery from the staggering alone, $\chi^2$ falls from 37.4 to 16.7 for $\ell=2.0$ planes (95\% interval 1.3 to 3.5), and the build-up of Fig.~\ref{fig:dft}b then follows within error. The flexoelectric term falls from 104.9 to 22.2 but requires $\ell=3.6$ planes (1.4~nm). Interface steps that vary along the layer spread the averaged profile in the same way, so $\ell$ is an upper bound on the intrinsic correlation length. The profile alone therefore cannot exclude a broadened flexoelectric response; the calculations, which include the stiffness, do (Fig.~\ref{fig:dft}a).

\paragraph{Other mechanisms.} Rotostriction followed by flexoelectricity \cite{morozovska2012,morozovska2012roto} is contained in the flexoelectric fit, since the strain is measured on the same planes, and its gradient is confined to the first one or two planes. In (111) \SRO\ films the calculated flexoelectric response, about 1~pm at $9\times10^6$~m$^{-1}$, would give about 0.3~pm at the measured shear gradient of $2.5\times10^6$~m$^{-1}$, against an observed Ru displacement of 15~pm, and the tilt and the polar distortion vanish together near the interface \cite{peng2024flexoelectric}; a tilt-driven contribution was not separated there. Oxygen vacancies can polarise \STO/\SRO\ superlattices \cite{lin2022colossal}, but the relaxations contain none and give the same profile, and a vacancy gradient would not follow the tilt at both faces of every layer while leaving the Ti unshifted.

\paragraph{Asymmetry of the two faces.} The shift from the lower face exceeds that from the upper by \DmiDelta~$\pm$~\DmiDeltaSem~pm (\DmiNpos\ of \DmiNfields\ fields; at most \DmiDeltaHi~pm at 95\%). The tilt starts lower at the intermixed lower interface ($f_0=0.34\pm0.12$ against $0.49\pm0.10$ from the staggering), for which the rotopolar form predicts a 1.2 times larger sum; the measured sums are 2.4 and 1.9~pm.

\begin{figure}[!htbp]
	\centering
	\includegraphics[width=1.0\textwidth]{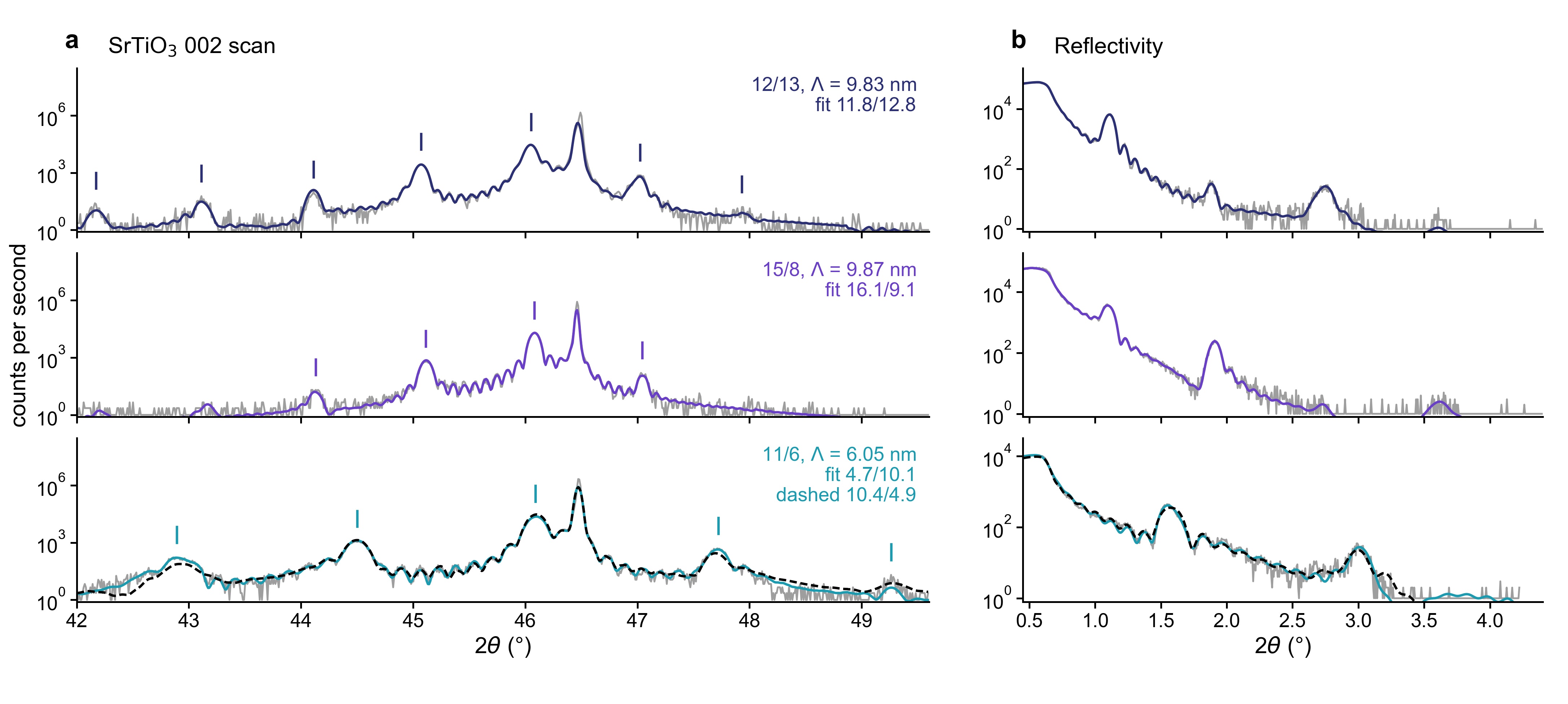}
	\caption{\textbf{X-ray diffraction of the three superlattices.} One layer stack per sample, fitted to both scans. (\textbf{a})~Specular scans about \STO\ 002 (grey) with the dynamical fit (colour); ticks, the satellites whose spacing gives the bilayer period $\Lambda$. (\textbf{b})~Reflectivity (grey) with the Parratt fit (colour). Labels, \SRO/\STO\ thickness in unit cells counted in HAADF, $\Lambda$ and the fitted thicknesses. Each fit is at the \SRO\ fraction with the lowest summed misfit; for the 11/6 superlattice the dashed curves are the solution with thick \SRO, as seen in HAADF.}
	\label{S-figs:xrdfits}
\end{figure}

\begin{figure}[!htbp]
	\centering
	\includegraphics[width=1.0\textwidth]{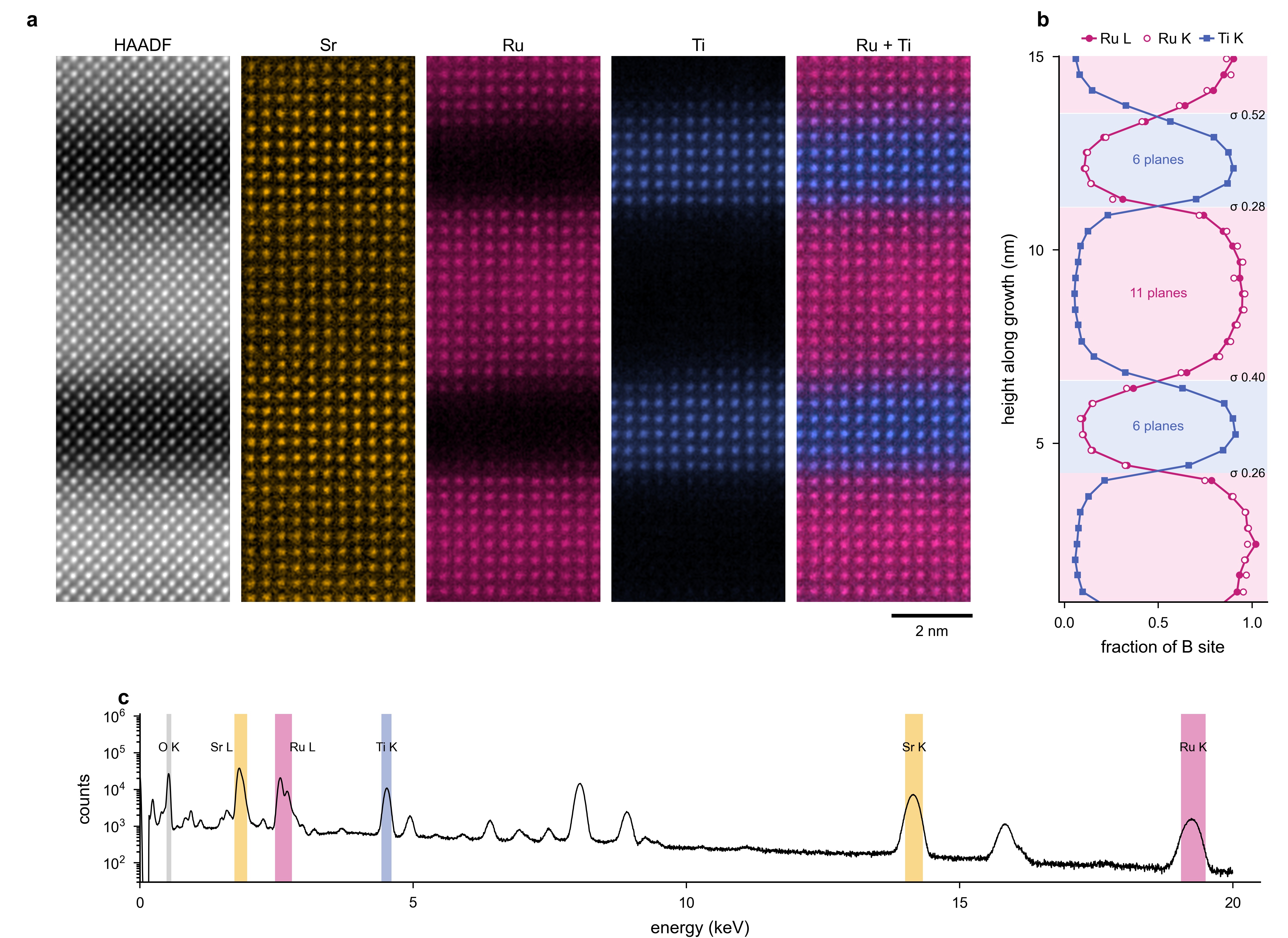}
	\caption{\textbf{Composition of the 11/6 superlattice} by atomic-resolution EDS. (\textbf{a})~HAADF image and Sr, Ru and Ti maps (drift-corrected, filtered for display). (\textbf{b})~Fraction of Ru and Ti on each $B$ plane (open, Ru from the K line); $\sigma$, error-function width of each interface in nm. (\textbf{c})~Summed spectrum with the integration windows.}
	\label{S-figs:eds}
\end{figure}

\begin{figure}[!htbp]
	\centering
	\includegraphics[width=1.0\textwidth]{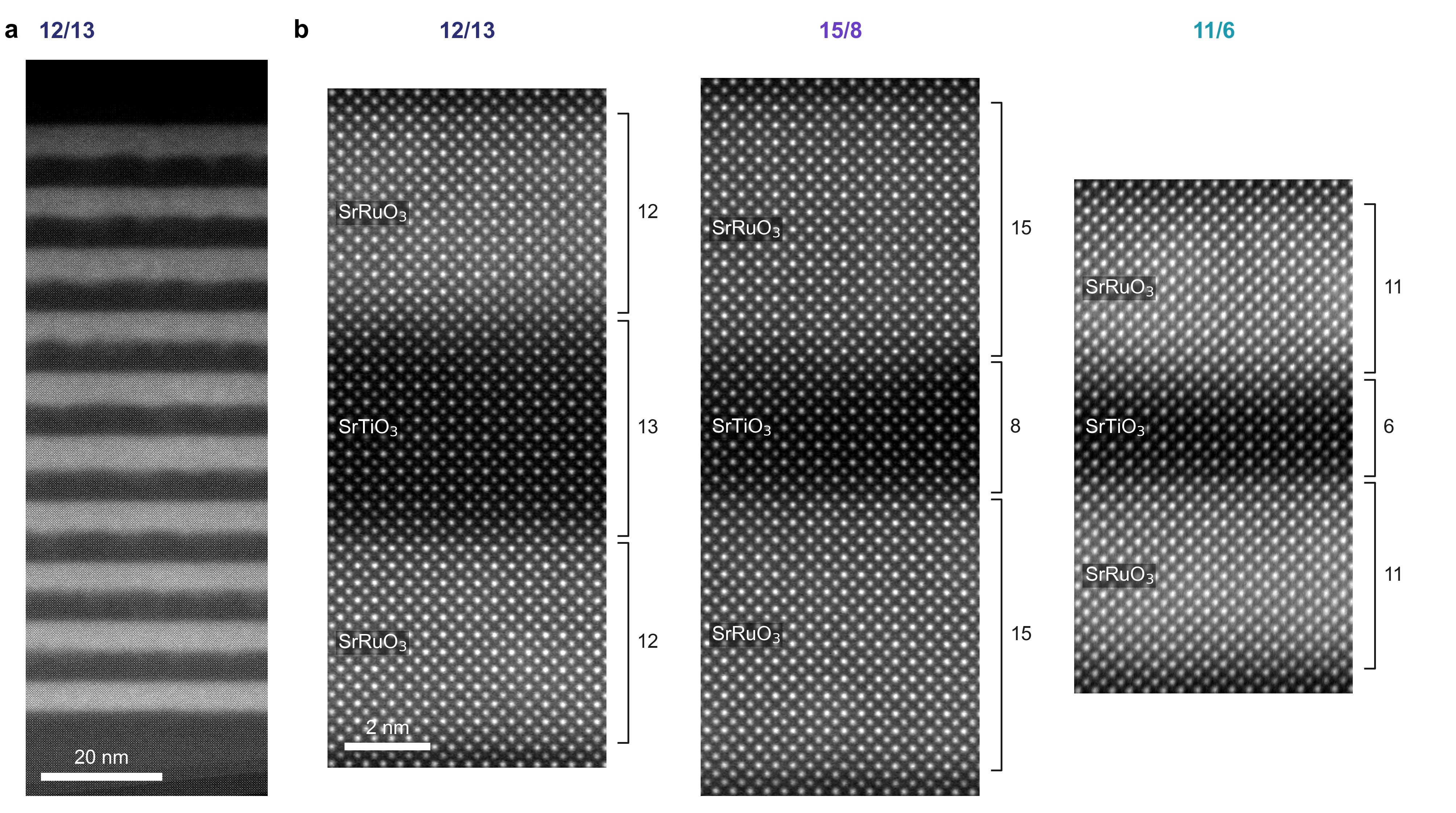}
	\caption{\textbf{Long-range HAADF of the superlattices.} (\textbf{a})~The whole 12/13 stack on the substrate, one registered 800~kx field, 40~nm wide (bright, \SRO; dark, \STO; growth up). (\textbf{b})~One \SRO/\STO/\SRO\ unit of each superlattice, 6.5~nm wide and at the same scale, aligned on the centre of the \STO\ layer; each is a registered frame sum (2.25~Mx for the 12/13 and 15/8, 3.2~Mx for the 11/6) whose layer counts equal the sample's, and the slow intensity variation from the specimen thickness is divided out for display. Brackets mark the layers; the numbers are the cell counts of the field shown, as used throughout (median over all column lines of the field). Single layers in a stack differ from these by about one cell. Scale bars, 20~nm (\textbf{a}) and 2~nm (\textbf{b}).}
	\label{S-figs:longrange}
\end{figure}

\paragraph{Superlattices with other layer thicknesses.} The 15/8 and 11/6 superlattices were grown and analysed in the same way. Satellites about \STO\ 002 give bilayer periods of 9.83, 9.87 and 6.05~nm for the 12/13, 15/8 and 11/6 superlattices (fig.~\ref{S-figs:xrdfits}a), and the X-ray fits return the HAADF layers to within one cell for the 12/13 and the HAADF \SRO\ fraction to within 0.02 for the 15/8. For the 11/6 the X-ray scans do not fix which layer is thicker: exchanging the two gives nearly the same satellites, and the 002 scan favours thin \SRO\ through one weak satellite. HAADF and EDS show directly that the \SRO\ is the thicker layer (fig.~\ref{S-figs:eds}), and layer thicknesses are taken from HAADF throughout; the X-ray periods of the 15/8 and 11/6 differ from the HAADF counts (for the 11/6, 6.0 against 6.6~nm), as expected if the layers vary over the millimetre X-ray footprint. The whole 12/13 stack and one \SRO/\STO/\SRO\ unit of each superlattice are shown in fig.~\ref{S-figs:longrange}. Because these interfaces carry more steps, the shift is quoted over flat regions: column lines inside runs of at least eight lines (about 3~nm) at the modal layer thickness, a rule fixed in advance and applied to every sample (0.60 to 0.71 of the lines). Over all lines, steps included, the shift is $0.41\pm0.05$, $0.46\pm0.07$ and $0.08\pm0.11$~pm in the 12/13, 15/8 and 11/6 superlattices, against $0.28\pm0.04$, $0.58\pm0.08$ and $0.08\pm0.12$~pm over flat regions: the null in the 11/6 holds either way, while the difference between the 12/13 and 15/8 appears only once the steps are excluded. The staggering depends on the image sampling, so it is compared at 3.2~Mx; its rise into the layer, which shows no consistent dependence on magnification, uses the 2.25 and 3.2~Mx fields together.

\begin{figure}[!htbp]
	\centering
	\includegraphics[width=0.68\textwidth]{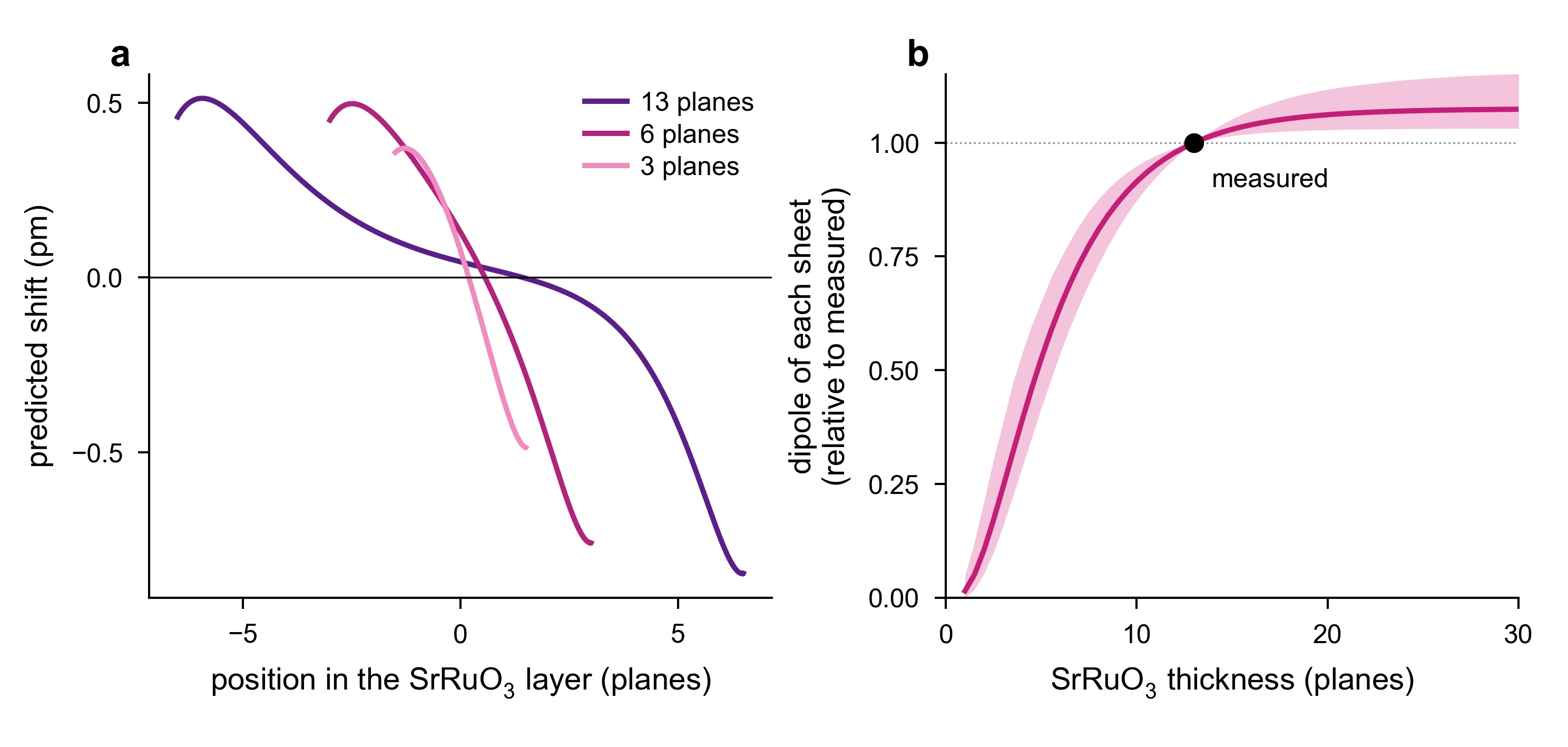}
	\caption{\textbf{Overlap of the two sheets}, from the recovery curves and coupling fitted to the 12/13 superlattice with the interior tilt and its recovery held fixed. (\textbf{a})~Predicted shift through layers of 13, 6 and 3 planes: in thin layers the two sheets overlap and cancel. (\textbf{b})~Dipole of each sheet against layer thickness $N$, relative to the measured layers (point); band, 68\% interval from the uncertainties of $f_0$ and $\xi$. An 11-plane layer keeps 0.95 of it, so overlap alone cannot remove the shift in the 11-cell layers of the 11/6 superlattice (Fig.~\ref{fig:tuning}), where instead the tilt does not recover.}
	\label{S-fig:design}
\end{figure}

\begin{figure}[!htbp]
	\centering
	\includegraphics[width=1.0\textwidth]{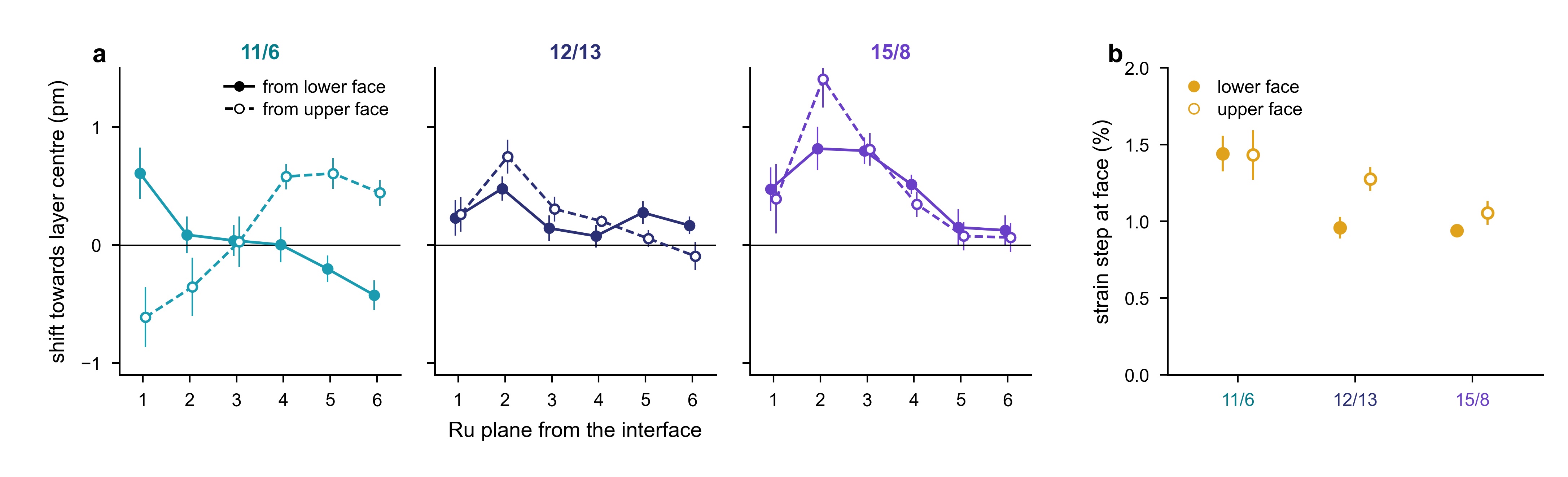}
	\caption{\textbf{The two faces of each layer.} (\textbf{a})~Ru shift towards the layer centre read from the lower (filled) and upper (open) interface separately, flat regions. In the 12/13 and 15/8 superlattices both faces push the Ru inwards by the same amount; in the 11/6 the two faces have opposite sign, so the Ru planes move the same way at both, an even displacement. (\textbf{b})~Out-of-plane strain step of the Sr lattice at the lower (filled) and upper (open) interface. Mean $\pm$ s.e.m. over fields.}
	\label{S-figs:faces}
\end{figure}

\paragraph{Layer series.} From the 12/13 to the 15/8 superlattice (thicker \SRO, thinner spacer) the interior tilt and its recovery double, and over flat regions the shift rises from $0.28\pm0.04$~pm (positive in 18 of 20 fields) to $0.58\pm0.08$~pm (16 of 16; Welch $p=0.004$). In 11-cell \SRO\ layers on a 6-cell spacer the tilt stays near its interface value and the shift is $0.08\pm0.12$~pm; with the recovery of the 12/13 layers, an 11-cell layer would keep 0.95 of the sheet dipole (fig.~\ref{S-fig:design}), so the overlap of the sheets does not remove the shift. Read from each interface separately, the Ru planes move inwards from both faces in the 12/13 and 15/8 superlattices, whereas in the 11/6 the shift has opposite sign at the two faces, so the first planes move the same way at both (fig.~\ref{S-figs:faces}a). A second region of the 11/6 lamella has different layers (median 15/5 cells, 14 fields). There $S$ rises ($0.30\pm0.09$~pm) but the shift is absent ($-0.03\pm0.08$~pm), below the proportional fit (reduced $\chi^2$ 1.86 with it included). Why one lamella holds two layer sequences is not resolved; the region with 11/6 layers is closer to the X-ray period and is the one used throughout, including Fig.~\ref{fig:tuning}.

\paragraph{Strain step.} Through a 12/13 layer the out-of-plane strain of the Sr lattice steps at each face and is uniform inside, and the in-plane strain is zero throughout (fig.~\ref{S-figs:strain}). The same Sr lattice gives the shear strain and the lattice rotation. Averaged over each field, inside the \SRO\ layers of the 12/13 superlattice they are $\varepsilon_{xz}=0.04$\% and $\omega=-0.3$~mrad, against $\varepsilon_{zz}=1.12$\% (21 fields). Neither $\varepsilon_{xz}$, $\partial\varepsilon_{xz}/\partial x$ nor $\omega$ follows the local polar displacement (median correlation $-0.07$, $0.00$ and $+0.03$ over 59 layers). Because the layers are clamped in plane, the deviatoric strain is set by $\varepsilon_{zz}$ alone, so the strain step below is the only strain gradient left to test. The out-of-plane strain step at each face, from \SRO\ planes 2 and 3 against the two \STO\ planes beyond the face, is $1.12\pm0.07$\% in the 12/13 superlattice and is equal and opposite at the two faces in every superlattice (fig.~\ref{S-figs:faces}b). It is smallest in the 15/8 superlattice ($1.00\pm0.05$\%), where the shift is largest, and largest in the 11/6 ($1.44\pm0.13$\%), where the shift is small, so the shift falls as the step grows. The first Ru planes can also carry a part that is even about the layer centre, the same at both faces. Before the mistilt correction it was $0.18\pm0.20$, $0.17\pm0.12$ and $0.66\pm0.16$~pm in the 15/8, 12/13 and 11/6 superlattices (flat regions); after it, $0.04\pm0.15$, $-0.02\pm0.08$ and $0.61\pm0.14$~pm. In the layers whose tilt recovers it was therefore the mistilt offset of the more intermixed lower interface; in the 11/6 layers an even part of 0.6~pm remains. A strain-gradient term cannot produce it, since the opposite steps move the two faces in opposite directions, and it does not follow the asymmetry of the steps ($0.00\pm0.06$\% in the 11/6, $-0.16\pm0.03$\% in the 12/13); its origin remains open. The shift $A$ excludes the even part by construction.

\paragraph{EDS.} An EDS spectrum image of the 11/6 superlattice (604 sweeps over 16~min, each drift-corrected from its HAADF signal) was summed and resampled onto the lattice indexed from the HAADF columns (fig.~\ref{S-figs:eds}). For display only, the maps are Wiener filtered with the noise power of each spatial-frequency ring (after Kilaas); compositions use the unfiltered maps, folded along the layers after correcting the scan shear, with the Ru (L) and Ti (K) signals of each $B$ plane normalised to one. The layers hold 10 to 11 Ru and 6 Ti planes (period 6.6~nm); Ru from its K line agrees. As in the 12/13 superlattice, \SRO\ on \STO\ is the wider interface ($\sigma=0.40$ and 0.52~nm against 0.26 and 0.28~nm). The residual Ru in the \STO\ and Ti in the \SRO\ (about 0.1 and 0.05) is mostly probe spreading.

\FloatBarrier

\begin{figure}[!htbp]
	\centering
	\includegraphics[width=0.707\textwidth]{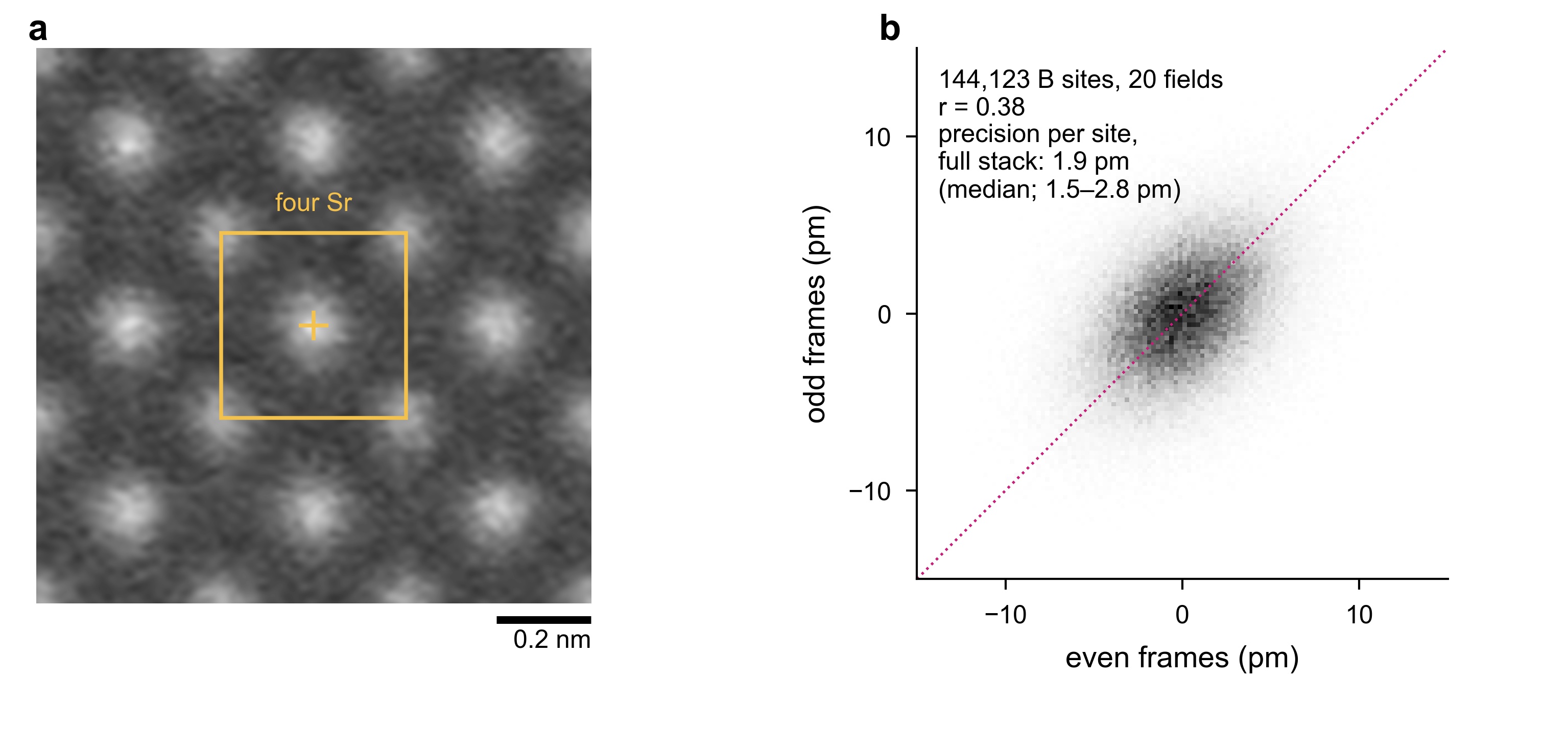}
	\caption{\textbf{Measurement of the displacement.} (\textbf{a})~A Ru column in its cage of four Sr columns (box); the displacement is the offset of the $B$ column from the centroid of the four Sr columns. (\textbf{b})~Displacement of every $B$ site from the even frames against that from the odd frames, all \NetN\ fields.}
	\label{S-figs:meas}
\end{figure}

\begin{figure}[!htbp]
	\centering
	\includegraphics[width=1.0\textwidth]{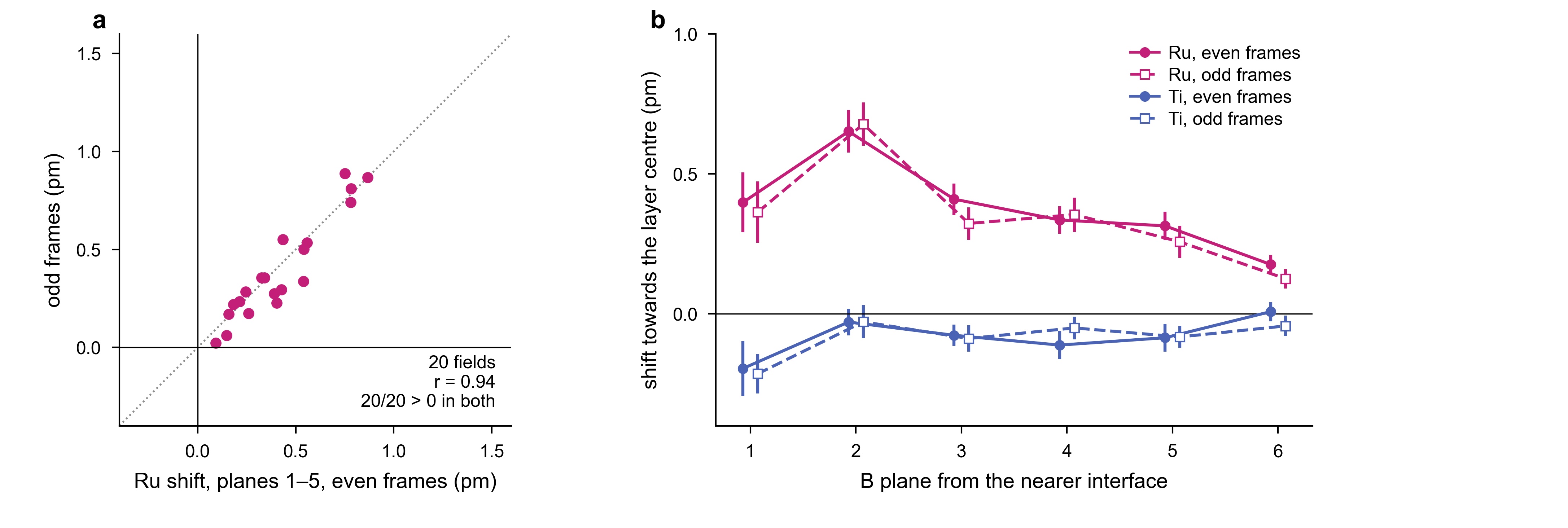}
	\caption{\textbf{Two independent halves of the data.} (\textbf{a})~Ru shift (planes 1--5) of each field from the even against the odd frames. (\textbf{b})~Profiles from each half, mean $\pm$ s.e.m.}
	\label{S-figs:halves}
\end{figure}

\begin{figure}[!htbp]
	\centering
	\includegraphics[width=0.815\textwidth]{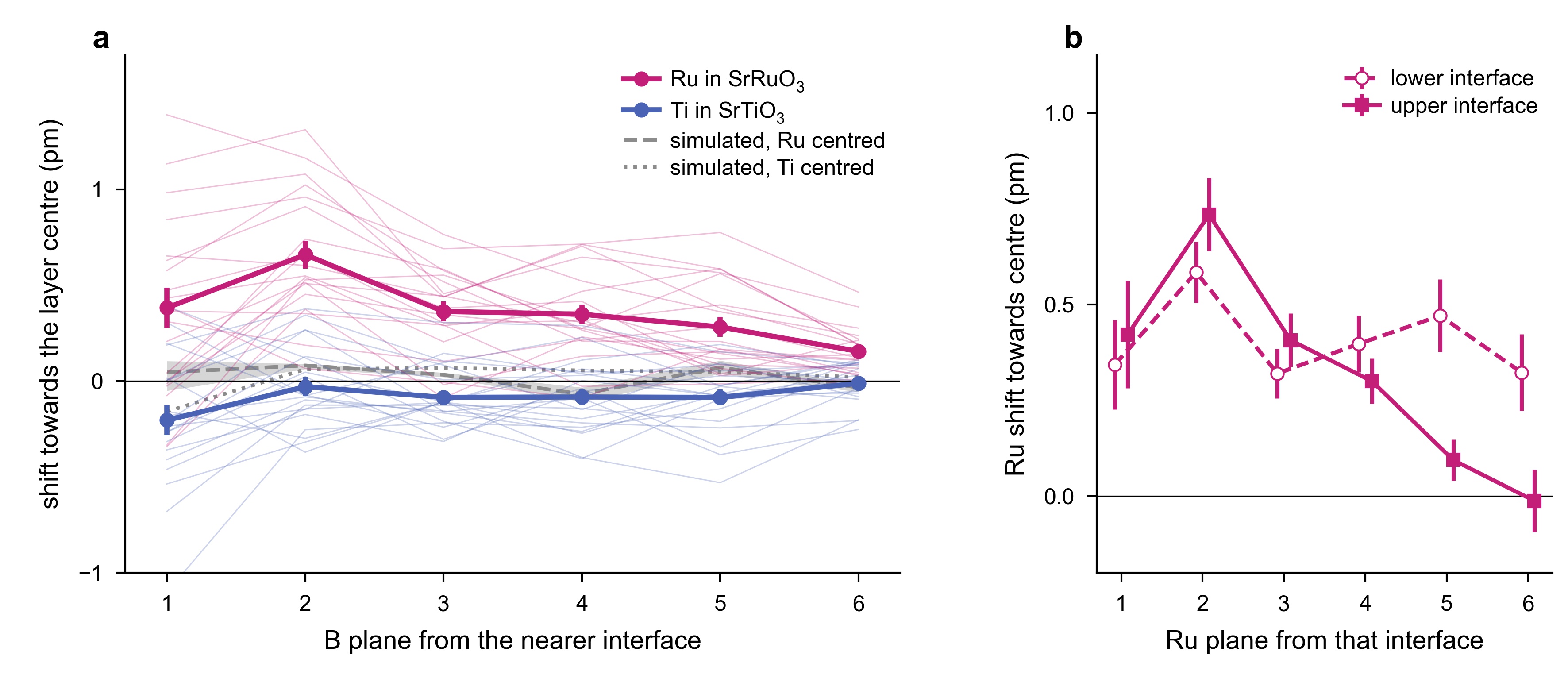}
	\caption{\textbf{All fields of view.} (\textbf{a})~$B$-cation displacement towards the layer centre against plane number from the nearer interface; thin lines, single fields; points, mean $\pm$ s.e.m.; grey, multislice simulation with all cations centred (\MsTmin--\MsTmax~nm). (\textbf{b})~Ru shift from the lower and upper interfaces separately.}
	\label{S-fig:profile}
\end{figure}

\begin{figure}[!htbp]
	\centering
	\includegraphics[width=1.0\textwidth]{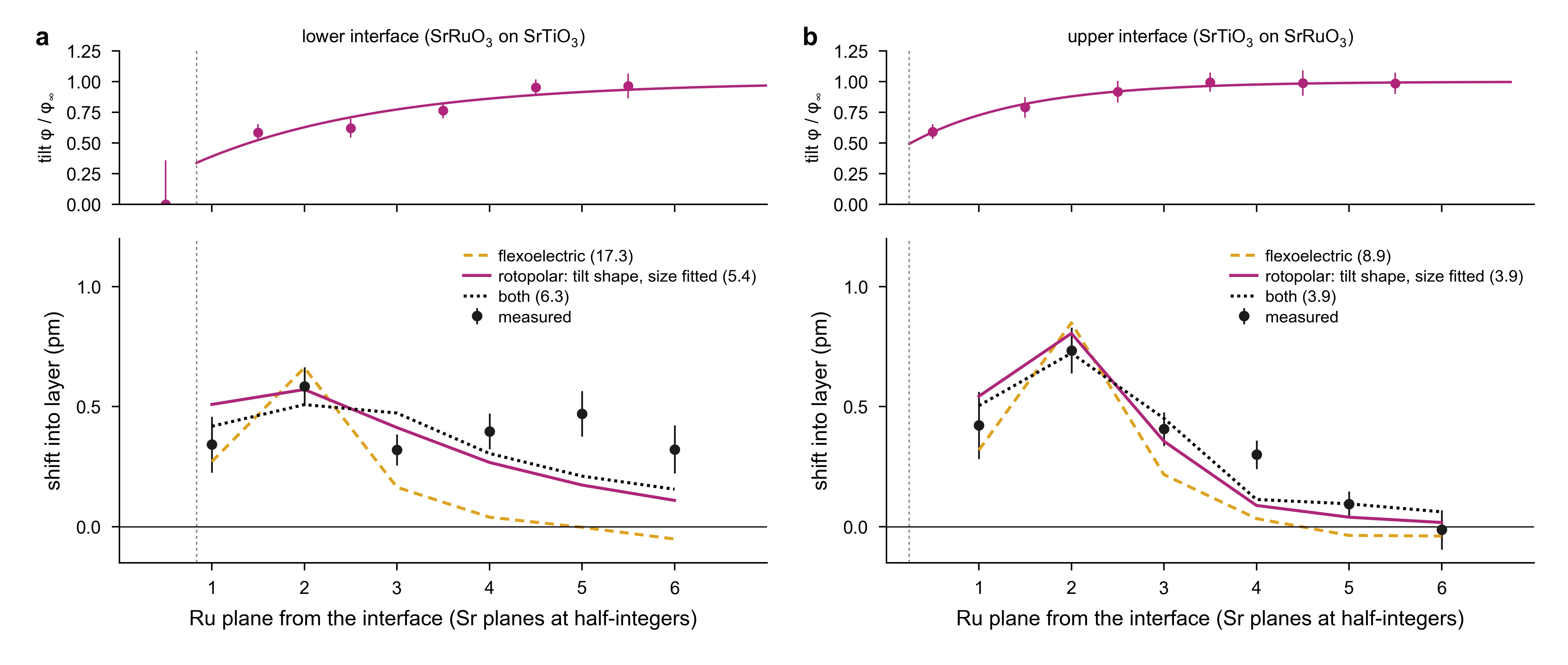}
	\caption{\textbf{Fits to the profile.} (\textbf{a})~Lower and (\textbf{b})~upper interface. Top: tilt relative to its interior value ($\phi\propto S$) with Eq.~(\ref{eq:phi}) ($f_0=0.34\pm0.12$, $\xi=2.0\pm0.5$ planes, lower; $0.49\pm0.10$ and $1.2\pm0.5$, upper; from the staggering alone). Bottom: shift into the layer with flexoelectric, rotopolar and combined fits, each with one free amplitude; reduced $\chi^2$ in brackets (no coupling, 25.1 and 21.8). Dotted, chemical interface.}
	\label{S-figs:fits}
\end{figure}

\clearpage
\bibliography{references,prl_extra}

\begin{thebibliography}{43}%
\makeatletter
\providecommand \@ifxundefined [1]{%
 \@ifx{#1\undefined}
}%
\providecommand \@ifnum [1]{%
 \ifnum #1\expandafter \@firstoftwo
 \else \expandafter \@secondoftwo
 \fi
}%
\providecommand \@ifx [1]{%
 \ifx #1\expandafter \@firstoftwo
 \else \expandafter \@secondoftwo
 \fi
}%
\providecommand \natexlab [1]{#1}%
\providecommand \enquote  [1]{``#1''}%
\providecommand \bibnamefont  [1]{#1}%
\providecommand \bibfnamefont [1]{#1}%
\providecommand \citenamefont [1]{#1}%
\providecommand \href@noop [0]{\@secondoftwo}%
\providecommand \href [0]{\begingroup \@sanitize@url \@href}%
\providecommand \@href[1]{\@@startlink{#1}\@@href}%
\providecommand \@@href[1]{\endgroup#1\@@endlink}%
\providecommand \@sanitize@url [0]{\catcode `\\12\catcode `\$12\catcode
  `\&12\catcode `\#12\catcode `\^12\catcode `\_12\catcode `\%12\relax}%
\providecommand \@@startlink[1]{}%
\providecommand \@@endlink[0]{}%
\providecommand \url  [0]{\begingroup\@sanitize@url \@url }%
\providecommand \@url [1]{\endgroup\@href {#1}{\urlprefix }}%
\providecommand \urlprefix  [0]{URL }%
\providecommand \Eprint [0]{\href }%
\providecommand \doibase [0]{https://doi.org/}%
\providecommand \selectlanguage [0]{\@gobble}%
\providecommand \bibinfo  [0]{\@secondoftwo}%
\providecommand \bibfield  [0]{\@secondoftwo}%
\providecommand \translation [1]{[#1]}%
\providecommand \BibitemOpen [0]{}%
\providecommand \bibitemStop [0]{}%
\providecommand \bibitemNoStop [0]{.\EOS\space}%
\providecommand \EOS [0]{\spacefactor3000\relax}%
\providecommand \BibitemShut  [1]{\csname bibitem#1\endcsname}%
\let\auto@bib@innerbib\@empty
\bibitem [{\citenamefont {Anderson}\ and\ \citenamefont
  {Blount}(1965)}]{anderson1965symmetry}%
  \BibitemOpen
  \bibfield  {author} {\bibinfo {author} {\bibfnamefont {P.~W.}\ \bibnamefont
  {Anderson}}\ and\ \bibinfo {author} {\bibfnamefont {E.~I.}\ \bibnamefont
  {Blount}},\ }\bibfield  {title} {\bibinfo {title} {Symmetry considerations on
  martensitic transformations: ``ferroelectric'' metals?},\ }\href
  {https://doi.org/10.1103/PhysRevLett.14.217} {\bibfield  {journal} {\bibinfo
  {journal} {Physical Review Letters}\ }\textbf {\bibinfo {volume} {14}},\
  \bibinfo {pages} {217} (\bibinfo {year} {1965})}\BibitemShut {NoStop}%
\bibitem [{\citenamefont {Shi}\ \emph {et~al.}(2013)\citenamefont {Shi},
  \citenamefont {Guo}, \citenamefont {Wang}, \citenamefont {Princep},
  \citenamefont {Khalyavin}, \citenamefont {Manuel}, \citenamefont {Michiue},
  \citenamefont {Sato}, \citenamefont {Tsuda}, \citenamefont {Yu},
  \citenamefont {Arai}, \citenamefont {Shirako}, \citenamefont {Akaogi},
  \citenamefont {Wang}, \citenamefont {Yamaura},\ and\ \citenamefont
  {Boothroyd}}]{shi2013ferroelectric}%
  \BibitemOpen
  \bibfield  {author} {\bibinfo {author} {\bibfnamefont {Y.}~\bibnamefont
  {Shi}}, \bibinfo {author} {\bibfnamefont {Y.}~\bibnamefont {Guo}}, \bibinfo
  {author} {\bibfnamefont {X.}~\bibnamefont {Wang}}, \bibinfo {author}
  {\bibfnamefont {A.~J.}\ \bibnamefont {Princep}}, \bibinfo {author}
  {\bibfnamefont {D.}~\bibnamefont {Khalyavin}}, \bibinfo {author}
  {\bibfnamefont {P.}~\bibnamefont {Manuel}}, \bibinfo {author} {\bibfnamefont
  {Y.}~\bibnamefont {Michiue}}, \bibinfo {author} {\bibfnamefont
  {A.}~\bibnamefont {Sato}}, \bibinfo {author} {\bibfnamefont {K.}~\bibnamefont
  {Tsuda}}, \bibinfo {author} {\bibfnamefont {S.}~\bibnamefont {Yu}}, \bibinfo
  {author} {\bibfnamefont {M.}~\bibnamefont {Arai}}, \bibinfo {author}
  {\bibfnamefont {Y.}~\bibnamefont {Shirako}}, \bibinfo {author} {\bibfnamefont
  {M.}~\bibnamefont {Akaogi}}, \bibinfo {author} {\bibfnamefont
  {N.}~\bibnamefont {Wang}}, \bibinfo {author} {\bibfnamefont {K.}~\bibnamefont
  {Yamaura}},\ and\ \bibinfo {author} {\bibfnamefont {A.~T.}\ \bibnamefont
  {Boothroyd}},\ }\bibfield  {title} {\bibinfo {title} {A ferroelectric-like
  structural transition in a metal},\ }\href {https://doi.org/10.1038/nmat3754}
  {\bibfield  {journal} {\bibinfo  {journal} {Nature Materials}\ }\textbf
  {\bibinfo {volume} {12}},\ \bibinfo {pages} {1024} (\bibinfo {year}
  {2013})}\BibitemShut {NoStop}%
\bibitem [{\citenamefont {Kim}\ \emph {et~al.}(2016)\citenamefont {Kim},
  \citenamefont {Puggioni}, \citenamefont {Yuan}, \citenamefont {Xie},
  \citenamefont {Zhou}, \citenamefont {Campbell}, \citenamefont {Ryan},
  \citenamefont {Choi}, \citenamefont {Kim}, \citenamefont {Patzner},
  \citenamefont {Ryu}, \citenamefont {Podkaminer}, \citenamefont {Irwin},
  \citenamefont {Ma}, \citenamefont {Fennie}, \citenamefont {Rzchowski},
  \citenamefont {Pan}, \citenamefont {Gopalan}, \citenamefont {Rondinelli},\
  and\ \citenamefont {Eom}}]{kim2016polar}%
  \BibitemOpen
  \bibfield  {author} {\bibinfo {author} {\bibfnamefont {T.~H.}\ \bibnamefont
  {Kim}}, \bibinfo {author} {\bibfnamefont {D.}~\bibnamefont {Puggioni}},
  \bibinfo {author} {\bibfnamefont {Y.}~\bibnamefont {Yuan}}, \bibinfo {author}
  {\bibfnamefont {L.}~\bibnamefont {Xie}}, \bibinfo {author} {\bibfnamefont
  {H.}~\bibnamefont {Zhou}}, \bibinfo {author} {\bibfnamefont {N.}~\bibnamefont
  {Campbell}}, \bibinfo {author} {\bibfnamefont {P.~J.}\ \bibnamefont {Ryan}},
  \bibinfo {author} {\bibfnamefont {Y.}~\bibnamefont {Choi}}, \bibinfo {author}
  {\bibfnamefont {J.-W.}\ \bibnamefont {Kim}}, \bibinfo {author} {\bibfnamefont
  {J.~R.}\ \bibnamefont {Patzner}}, \bibinfo {author} {\bibfnamefont
  {S.}~\bibnamefont {Ryu}}, \bibinfo {author} {\bibfnamefont {J.~P.}\
  \bibnamefont {Podkaminer}}, \bibinfo {author} {\bibfnamefont
  {J.}~\bibnamefont {Irwin}}, \bibinfo {author} {\bibfnamefont
  {Y.}~\bibnamefont {Ma}}, \bibinfo {author} {\bibfnamefont {C.~J.}\
  \bibnamefont {Fennie}}, \bibinfo {author} {\bibfnamefont {M.~S.}\
  \bibnamefont {Rzchowski}}, \bibinfo {author} {\bibfnamefont {X.~Q.}\
  \bibnamefont {Pan}}, \bibinfo {author} {\bibfnamefont {V.}~\bibnamefont
  {Gopalan}}, \bibinfo {author} {\bibfnamefont {J.~M.}\ \bibnamefont
  {Rondinelli}},\ and\ \bibinfo {author} {\bibfnamefont {C.~B.}\ \bibnamefont
  {Eom}},\ }\bibfield  {title} {\bibinfo {title} {Polar metals by geometric
  design},\ }\href {https://doi.org/10.1038/nature17628} {\bibfield  {journal}
  {\bibinfo  {journal} {Nature}\ }\textbf {\bibinfo {volume} {533}},\ \bibinfo
  {pages} {68} (\bibinfo {year} {2016})}\BibitemShut {NoStop}%
\bibitem [{\citenamefont {Puggioni}\ and\ \citenamefont
  {Rondinelli}(2014)}]{puggioni2014designing}%
  \BibitemOpen
  \bibfield  {author} {\bibinfo {author} {\bibfnamefont {D.}~\bibnamefont
  {Puggioni}}\ and\ \bibinfo {author} {\bibfnamefont {J.~M.}\ \bibnamefont
  {Rondinelli}},\ }\bibfield  {title} {\bibinfo {title} {Designing a robustly
  metallic noncenstrosymmetric ruthenate oxide with large thermopower
  anisotropy},\ }\href {https://doi.org/10.1038/ncomms4432} {\bibfield
  {journal} {\bibinfo  {journal} {Nature Communications}\ }\textbf {\bibinfo
  {volume} {5}},\ \bibinfo {pages} {3432} (\bibinfo {year} {2014})}\BibitemShut
  {NoStop}%
\bibitem [{\citenamefont {Benedek}\ and\ \citenamefont
  {Birol}(2016)}]{benedek2016ferroelectric}%
  \BibitemOpen
  \bibfield  {author} {\bibinfo {author} {\bibfnamefont {N.~A.}\ \bibnamefont
  {Benedek}}\ and\ \bibinfo {author} {\bibfnamefont {T.}~\bibnamefont
  {Birol}},\ }\bibfield  {title} {\bibinfo {title} {{`Ferroelectric' metals
  reexamined: fundamental mechanisms and design considerations for new
  materials}},\ }\href {https://doi.org/10.1039/C5TC03856A} {\bibfield
  {journal} {\bibinfo  {journal} {Journal of Materials Chemistry C}\ }\textbf
  {\bibinfo {volume} {4}},\ \bibinfo {pages} {4000} (\bibinfo {year}
  {2016})}\BibitemShut {NoStop}%
\bibitem [{\citenamefont {Bhowal}\ and\ \citenamefont
  {Spaldin}(2023)}]{bhowal2023polar}%
  \BibitemOpen
  \bibfield  {author} {\bibinfo {author} {\bibfnamefont {S.}~\bibnamefont
  {Bhowal}}\ and\ \bibinfo {author} {\bibfnamefont {N.~A.}\ \bibnamefont
  {Spaldin}},\ }\bibfield  {title} {\bibinfo {title} {Polar metals: principles
  and prospects},\ }\href
  {https://doi.org/10.1146/annurev-matsci-080921-105501} {\bibfield  {journal}
  {\bibinfo  {journal} {Annual Review of Materials Research}\ }\textbf
  {\bibinfo {volume} {53}},\ \bibinfo {pages} {53} (\bibinfo {year}
  {2023})}\BibitemShut {NoStop}%
\bibitem [{\citenamefont {Meng}\ \emph {et~al.}(2019)\citenamefont {Meng},
  \citenamefont {Wang}, \citenamefont {Fathima}, \citenamefont {Ghosh},
  \citenamefont {Saghayezhian}, \citenamefont {Taylor}, \citenamefont {Jin},
  \citenamefont {Zhu}, \citenamefont {Pantelides}, \citenamefont {Zhang},
  \citenamefont {Plummer},\ and\ \citenamefont {Guo}}]{meng2019interface}%
  \BibitemOpen
  \bibfield  {author} {\bibinfo {author} {\bibfnamefont {M.}~\bibnamefont
  {Meng}}, \bibinfo {author} {\bibfnamefont {Z.}~\bibnamefont {Wang}}, \bibinfo
  {author} {\bibfnamefont {A.}~\bibnamefont {Fathima}}, \bibinfo {author}
  {\bibfnamefont {S.}~\bibnamefont {Ghosh}}, \bibinfo {author} {\bibfnamefont
  {M.}~\bibnamefont {Saghayezhian}}, \bibinfo {author} {\bibfnamefont
  {J.}~\bibnamefont {Taylor}}, \bibinfo {author} {\bibfnamefont
  {R.}~\bibnamefont {Jin}}, \bibinfo {author} {\bibfnamefont {Y.}~\bibnamefont
  {Zhu}}, \bibinfo {author} {\bibfnamefont {S.~T.}\ \bibnamefont {Pantelides}},
  \bibinfo {author} {\bibfnamefont {J.}~\bibnamefont {Zhang}}, \bibinfo
  {author} {\bibfnamefont {E.~W.}\ \bibnamefont {Plummer}},\ and\ \bibinfo
  {author} {\bibfnamefont {H.}~\bibnamefont {Guo}},\ }\bibfield  {title}
  {\bibinfo {title} {Interface-induced magnetic polar metal phase in complex
  oxides},\ }\href {https://doi.org/10.1038/s41467-019-13270-7} {\bibfield
  {journal} {\bibinfo  {journal} {Nature Communications}\ }\textbf {\bibinfo
  {volume} {10}},\ \bibinfo {pages} {5248} (\bibinfo {year}
  {2019})}\BibitemShut {NoStop}%
\bibitem [{\citenamefont {Cao}\ \emph {et~al.}(2018)\citenamefont {Cao},
  \citenamefont {Wang}, \citenamefont {Park}, \citenamefont {Yuan},
  \citenamefont {Liu}, \citenamefont {Nikitin}, \citenamefont {Akamatsu},
  \citenamefont {Kareev}, \citenamefont {Middey}, \citenamefont {Meyers},
  \citenamefont {Thompson}, \citenamefont {Ryan}, \citenamefont {Shafer},
  \citenamefont {N’Diaye}, \citenamefont {Arenholz}, \citenamefont {Gopalan},
  \citenamefont {Zhu}, \citenamefont {Rabe},\ and\ \citenamefont
  {Chakhalian}}]{cao2018artificial}%
  \BibitemOpen
  \bibfield  {author} {\bibinfo {author} {\bibfnamefont {Y.}~\bibnamefont
  {Cao}}, \bibinfo {author} {\bibfnamefont {Z.}~\bibnamefont {Wang}}, \bibinfo
  {author} {\bibfnamefont {S.~Y.}\ \bibnamefont {Park}}, \bibinfo {author}
  {\bibfnamefont {Y.}~\bibnamefont {Yuan}}, \bibinfo {author} {\bibfnamefont
  {X.}~\bibnamefont {Liu}}, \bibinfo {author} {\bibfnamefont {S.~M.}\
  \bibnamefont {Nikitin}}, \bibinfo {author} {\bibfnamefont {H.}~\bibnamefont
  {Akamatsu}}, \bibinfo {author} {\bibfnamefont {M.}~\bibnamefont {Kareev}},
  \bibinfo {author} {\bibfnamefont {S.}~\bibnamefont {Middey}}, \bibinfo
  {author} {\bibfnamefont {D.}~\bibnamefont {Meyers}}, \bibinfo {author}
  {\bibfnamefont {P.}~\bibnamefont {Thompson}}, \bibinfo {author}
  {\bibfnamefont {P.~J.}\ \bibnamefont {Ryan}}, \bibinfo {author}
  {\bibfnamefont {P.}~\bibnamefont {Shafer}}, \bibinfo {author} {\bibfnamefont
  {A.}~\bibnamefont {N’Diaye}}, \bibinfo {author} {\bibfnamefont
  {E.}~\bibnamefont {Arenholz}}, \bibinfo {author} {\bibfnamefont
  {V.}~\bibnamefont {Gopalan}}, \bibinfo {author} {\bibfnamefont
  {Y.}~\bibnamefont {Zhu}}, \bibinfo {author} {\bibfnamefont {K.~M.}\
  \bibnamefont {Rabe}},\ and\ \bibinfo {author} {\bibfnamefont
  {J.}~\bibnamefont {Chakhalian}},\ }\bibfield  {title} {\bibinfo {title}
  {Artificial two-dimensional polar metal at room temperature},\ }\href
  {https://doi.org/10.1038/s41467-018-03964-9} {\bibfield  {journal} {\bibinfo
  {journal} {Nature Communications}\ }\textbf {\bibinfo {volume} {9}},\
  \bibinfo {pages} {1547} (\bibinfo {year} {2018})}\BibitemShut {NoStop}%
\bibitem [{\citenamefont {Peng}\ \emph {et~al.}(2024)\citenamefont {Peng},
  \citenamefont {Park}, \citenamefont {Roh}, \citenamefont {Mun}, \citenamefont
  {Ju}, \citenamefont {Kim}, \citenamefont {Ko}, \citenamefont {Liang},
  \citenamefont {Hahn}, \citenamefont {Zhang}, \citenamefont {Sanchez},
  \citenamefont {Walker}, \citenamefont {Hindmarsh}, \citenamefont {Si},
  \citenamefont {Jo}, \citenamefont {Jo}, \citenamefont {Kim}, \citenamefont
  {Kim}, \citenamefont {Wang}, \citenamefont {Kim}, \citenamefont {Lee},
  \citenamefont {Noh},\ and\ \citenamefont {Lee}}]{peng2024flexoelectric}%
  \BibitemOpen
  \bibfield  {author} {\bibinfo {author} {\bibfnamefont {W.}~\bibnamefont
  {Peng}}, \bibinfo {author} {\bibfnamefont {S.~Y.}\ \bibnamefont {Park}},
  \bibinfo {author} {\bibfnamefont {C.~J.}\ \bibnamefont {Roh}}, \bibinfo
  {author} {\bibfnamefont {J.}~\bibnamefont {Mun}}, \bibinfo {author}
  {\bibfnamefont {H.}~\bibnamefont {Ju}}, \bibinfo {author} {\bibfnamefont
  {J.}~\bibnamefont {Kim}}, \bibinfo {author} {\bibfnamefont {E.~K.}\
  \bibnamefont {Ko}}, \bibinfo {author} {\bibfnamefont {Z.}~\bibnamefont
  {Liang}}, \bibinfo {author} {\bibfnamefont {S.}~\bibnamefont {Hahn}},
  \bibinfo {author} {\bibfnamefont {J.}~\bibnamefont {Zhang}}, \bibinfo
  {author} {\bibfnamefont {A.~M.}\ \bibnamefont {Sanchez}}, \bibinfo {author}
  {\bibfnamefont {D.}~\bibnamefont {Walker}}, \bibinfo {author} {\bibfnamefont
  {S.}~\bibnamefont {Hindmarsh}}, \bibinfo {author} {\bibfnamefont
  {L.}~\bibnamefont {Si}}, \bibinfo {author} {\bibfnamefont {Y.~J.}\
  \bibnamefont {Jo}}, \bibinfo {author} {\bibfnamefont {Y.}~\bibnamefont {Jo}},
  \bibinfo {author} {\bibfnamefont {T.~H.}\ \bibnamefont {Kim}}, \bibinfo
  {author} {\bibfnamefont {C.}~\bibnamefont {Kim}}, \bibinfo {author}
  {\bibfnamefont {L.}~\bibnamefont {Wang}}, \bibinfo {author} {\bibfnamefont
  {M.}~\bibnamefont {Kim}}, \bibinfo {author} {\bibfnamefont {J.~S.}\
  \bibnamefont {Lee}}, \bibinfo {author} {\bibfnamefont {T.~W.}\ \bibnamefont
  {Noh}},\ and\ \bibinfo {author} {\bibfnamefont {D.}~\bibnamefont {Lee}},\
  }\bibfield  {title} {\bibinfo {title} {Flexoelectric polarizing and control
  of a ferromagnetic metal},\ }\href
  {https://doi.org/10.1038/s41567-023-02333-8} {\bibfield  {journal} {\bibinfo
  {journal} {Nature Physics}\ }\textbf {\bibinfo {volume} {20}},\ \bibinfo
  {pages} {450} (\bibinfo {year} {2024})}\BibitemShut {NoStop}%
\bibitem [{\citenamefont {Shi}\ \emph {et~al.}(2026)\citenamefont {Shi},
  \citenamefont {Lei}, \citenamefont {Hou}, \citenamefont {Wang}, \citenamefont
  {Wang}, \citenamefont {Cai}, \citenamefont {Deng}, \citenamefont {Xie},
  \citenamefont {Zhang}, \citenamefont {Tian}, \citenamefont {Zhang},
  \citenamefont {Yuan}, \citenamefont {Yu}, \citenamefont {Zhou}, \citenamefont
  {Li}, \citenamefont {Zhang}, \citenamefont {Wu}, \citenamefont {Zhang},
  \citenamefont {Gauquelin}, \citenamefont {Liu}, \citenamefont {Hu},
  \citenamefont {Sun}, \citenamefont {Verbeeck}, \citenamefont {Li},
  \citenamefont {Chen}, \citenamefont {Sheng}, \citenamefont {Chen},
  \citenamefont {Chen},\ and\ \citenamefont {Shen}}]{shi2026ferromagnetic}%
  \BibitemOpen
  \bibfield  {author} {\bibinfo {author} {\bibfnamefont {W.}~\bibnamefont
  {Shi}}, \bibinfo {author} {\bibfnamefont {H.}~\bibnamefont {Lei}}, \bibinfo
  {author} {\bibfnamefont {D.}~\bibnamefont {Hou}}, \bibinfo {author}
  {\bibfnamefont {H.}~\bibnamefont {Wang}}, \bibinfo {author} {\bibfnamefont
  {Z.}~\bibnamefont {Wang}}, \bibinfo {author} {\bibfnamefont {J.}~\bibnamefont
  {Cai}}, \bibinfo {author} {\bibfnamefont {Z.}~\bibnamefont {Deng}}, \bibinfo
  {author} {\bibfnamefont {Y.}~\bibnamefont {Xie}}, \bibinfo {author}
  {\bibfnamefont {J.}~\bibnamefont {Zhang}}, \bibinfo {author} {\bibfnamefont
  {D.}~\bibnamefont {Tian}}, \bibinfo {author} {\bibfnamefont {H.}~\bibnamefont
  {Zhang}}, \bibinfo {author} {\bibfnamefont {Z.}~\bibnamefont {Yuan}},
  \bibinfo {author} {\bibfnamefont {B.}~\bibnamefont {Yu}}, \bibinfo {author}
  {\bibfnamefont {T.}~\bibnamefont {Zhou}}, \bibinfo {author} {\bibfnamefont
  {J.}~\bibnamefont {Li}}, \bibinfo {author} {\bibfnamefont {J.}~\bibnamefont
  {Zhang}}, \bibinfo {author} {\bibfnamefont {J.}~\bibnamefont {Wu}}, \bibinfo
  {author} {\bibfnamefont {Z.}~\bibnamefont {Zhang}}, \bibinfo {author}
  {\bibfnamefont {N.}~\bibnamefont {Gauquelin}}, \bibinfo {author}
  {\bibfnamefont {B.}~\bibnamefont {Liu}}, \bibinfo {author} {\bibfnamefont
  {F.}~\bibnamefont {Hu}}, \bibinfo {author} {\bibfnamefont {J.}~\bibnamefont
  {Sun}}, \bibinfo {author} {\bibfnamefont {J.}~\bibnamefont {Verbeeck}},
  \bibinfo {author} {\bibfnamefont {Y.}~\bibnamefont {Li}}, \bibinfo {author}
  {\bibfnamefont {Z.}~\bibnamefont {Chen}}, \bibinfo {author} {\bibfnamefont
  {Z.}~\bibnamefont {Sheng}}, \bibinfo {author} {\bibfnamefont
  {Y.}~\bibnamefont {Chen}}, \bibinfo {author} {\bibfnamefont {Y.}~\bibnamefont
  {Chen}},\ and\ \bibinfo {author} {\bibfnamefont {B.}~\bibnamefont {Shen}},\
  }\bibfield  {title} {\bibinfo {title} {A ferromagnetic polar metal with
  efficient electrical switch of magnetism},\ }\href
  {https://doi.org/10.1002/adma.74269} {\bibfield  {journal} {\bibinfo
  {journal} {Advanced Materials}\ ,\ \bibinfo {pages} {e74269}} (\bibinfo
  {year} {2026})}\BibitemShut {NoStop}%
\bibitem [{\citenamefont {Lun}\ \emph {et~al.}(2026)\citenamefont {Lun},
  \citenamefont {Hu}, \citenamefont {Ren}, \citenamefont {Saeed}, \citenamefont
  {Gupta}, \citenamefont {Mundet}, \citenamefont {Pinto-Huguet}, \citenamefont
  {Santiso}, \citenamefont {Padilla-Pantoja}, \citenamefont {Caicedo~Roque},
  \citenamefont {Eriksen}, \citenamefont {Merino}, \citenamefont {Ma},
  \citenamefont {Li}, \citenamefont {Zhu}, \citenamefont {Tang}, \citenamefont
  {Pesquera}, \citenamefont {Wang}, \citenamefont {Hong}, \citenamefont
  {Arbiol},\ and\ \citenamefont {Catalan}}]{lun2026polarization}%
  \BibitemOpen
  \bibfield  {author} {\bibinfo {author} {\bibfnamefont {Y.}~\bibnamefont
  {Lun}}, \bibinfo {author} {\bibfnamefont {X.}~\bibnamefont {Hu}}, \bibinfo
  {author} {\bibfnamefont {Q.}~\bibnamefont {Ren}}, \bibinfo {author}
  {\bibfnamefont {U.}~\bibnamefont {Saeed}}, \bibinfo {author} {\bibfnamefont
  {K.}~\bibnamefont {Gupta}}, \bibinfo {author} {\bibfnamefont
  {B.}~\bibnamefont {Mundet}}, \bibinfo {author} {\bibfnamefont
  {I.}~\bibnamefont {Pinto-Huguet}}, \bibinfo {author} {\bibfnamefont
  {J.}~\bibnamefont {Santiso}}, \bibinfo {author} {\bibfnamefont
  {J.}~\bibnamefont {Padilla-Pantoja}}, \bibinfo {author} {\bibfnamefont
  {J.~M.}\ \bibnamefont {Caicedo~Roque}}, \bibinfo {author} {\bibfnamefont
  {M.~B.}\ \bibnamefont {Eriksen}}, \bibinfo {author} {\bibfnamefont
  {G.}~\bibnamefont {Merino}}, \bibinfo {author} {\bibfnamefont
  {Y.}~\bibnamefont {Ma}}, \bibinfo {author} {\bibfnamefont {Q.}~\bibnamefont
  {Li}}, \bibinfo {author} {\bibfnamefont {B.}~\bibnamefont {Zhu}}, \bibinfo
  {author} {\bibfnamefont {G.}~\bibnamefont {Tang}}, \bibinfo {author}
  {\bibfnamefont {D.}~\bibnamefont {Pesquera}}, \bibinfo {author}
  {\bibfnamefont {X.}~\bibnamefont {Wang}}, \bibinfo {author} {\bibfnamefont
  {J.}~\bibnamefont {Hong}}, \bibinfo {author} {\bibfnamefont {J.}~\bibnamefont
  {Arbiol}},\ and\ \bibinfo {author} {\bibfnamefont {G.}~\bibnamefont
  {Catalan}},\ }\bibfield  {title} {\bibinfo {title} {Polarization vortices in
  a ferromagnetic metal via twistronics},\ }\bibfield  {journal} {\bibinfo
  {journal} {Nature Materials}\ }\href
  {https://doi.org/10.1038/s41563-026-02755-8} {10.1038/s41563-026-02755-8}
  (\bibinfo {year} {2026}),\ \bibinfo {note} {published online 2 October 2026;
  volume and pages not yet assigned}\BibitemShut {NoStop}%
\bibitem [{\citenamefont {Haria}\ \emph {et~al.}(2026)\citenamefont {Haria},
  \citenamefont {Schnitzer}, \citenamefont {Britton}, \citenamefont {Li},
  \citenamefont {Irons}, \citenamefont {Linssen~Pitsaros}, \citenamefont
  {Banyas}, \citenamefont {Topore}, \citenamefont {Hoyes}, \citenamefont
  {Palos}, \citenamefont {Griffin}, \citenamefont {Inzani},\ and\ \citenamefont
  {Conroy}}]{haria2026polar}%
  \BibitemOpen
  \bibfield  {author} {\bibinfo {author} {\bibfnamefont {R.}~\bibnamefont
  {Haria}}, \bibinfo {author} {\bibfnamefont {N.}~\bibnamefont {Schnitzer}},
  \bibinfo {author} {\bibfnamefont {T.~B.}\ \bibnamefont {Britton}}, \bibinfo
  {author} {\bibfnamefont {Y.}~\bibnamefont {Li}}, \bibinfo {author}
  {\bibfnamefont {T.~J.~P.}\ \bibnamefont {Irons}}, \bibinfo {author}
  {\bibfnamefont {S.}~\bibnamefont {Linssen~Pitsaros}}, \bibinfo {author}
  {\bibfnamefont {E.}~\bibnamefont {Banyas}}, \bibinfo {author} {\bibfnamefont
  {G.}~\bibnamefont {Topore}}, \bibinfo {author} {\bibfnamefont
  {A.}~\bibnamefont {Hoyes}}, \bibinfo {author} {\bibfnamefont
  {M.}~\bibnamefont {Palos}}, \bibinfo {author} {\bibfnamefont {S.~M.}\
  \bibnamefont {Griffin}}, \bibinfo {author} {\bibfnamefont {K.}~\bibnamefont
  {Inzani}},\ and\ \bibinfo {author} {\bibfnamefont {M.~S.}\ \bibnamefont
  {Conroy}},\ }\href@noop {} {\bibinfo {title} {Polar topologies in a
  ferroelastic metal membrane}},\ \bibinfo {howpublished} {arXiv:2604.28120}
  (\bibinfo {year} {2026}),\ \bibinfo {note} {preprint}\BibitemShut {NoStop}%
\bibitem [{\citenamefont {Junquera}\ and\ \citenamefont
  {Ghosez}(2003)}]{junquera2003critical}%
  \BibitemOpen
  \bibfield  {author} {\bibinfo {author} {\bibfnamefont {J.}~\bibnamefont
  {Junquera}}\ and\ \bibinfo {author} {\bibfnamefont {P.}~\bibnamefont
  {Ghosez}},\ }\bibfield  {title} {\bibinfo {title} {Critical thickness for
  ferroelectricity in perovskite ultrathin films},\ }\href
  {https://doi.org/10.1038/nature01501} {\bibfield  {journal} {\bibinfo
  {journal} {Nature}\ }\textbf {\bibinfo {volume} {422}},\ \bibinfo {pages}
  {506} (\bibinfo {year} {2003})}\BibitemShut {NoStop}%
\bibitem [{\citenamefont {Stengel}\ and\ \citenamefont
  {Spaldin}(2006)}]{stengel2006origin}%
  \BibitemOpen
  \bibfield  {author} {\bibinfo {author} {\bibfnamefont {M.}~\bibnamefont
  {Stengel}}\ and\ \bibinfo {author} {\bibfnamefont {N.~A.}\ \bibnamefont
  {Spaldin}},\ }\bibfield  {title} {\bibinfo {title} {Origin of the dielectric
  dead layer in nanoscale capacitors},\ }\href
  {https://doi.org/10.1038/nature05148} {\bibfield  {journal} {\bibinfo
  {journal} {Nature}\ }\textbf {\bibinfo {volume} {443}},\ \bibinfo {pages}
  {679} (\bibinfo {year} {2006})}\BibitemShut {NoStop}%
\bibitem [{\citenamefont {Stengel}\ \emph {et~al.}(2009)\citenamefont
  {Stengel}, \citenamefont {Vanderbilt},\ and\ \citenamefont
  {Spaldin}}]{stengel2009enhancement}%
  \BibitemOpen
  \bibfield  {author} {\bibinfo {author} {\bibfnamefont {M.}~\bibnamefont
  {Stengel}}, \bibinfo {author} {\bibfnamefont {D.}~\bibnamefont
  {Vanderbilt}},\ and\ \bibinfo {author} {\bibfnamefont {N.~A.}\ \bibnamefont
  {Spaldin}},\ }\bibfield  {title} {\bibinfo {title} {Enhancement of
  ferroelectricity at metal–oxide interfaces},\ }\href
  {https://doi.org/10.1038/nmat2429} {\bibfield  {journal} {\bibinfo  {journal}
  {Nature Materials}\ }\textbf {\bibinfo {volume} {8}},\ \bibinfo {pages} {392}
  (\bibinfo {year} {2009})}\BibitemShut {NoStop}%
\bibitem [{\citenamefont {Yu}\ \emph {et~al.}(2012)\citenamefont {Yu},
  \citenamefont {Luo}, \citenamefont {Yi}, \citenamefont {Zhang}, \citenamefont
  {Rossell}, \citenamefont {Yang}, \citenamefont {You}, \citenamefont
  {Singh-Bhalla}, \citenamefont {Yang}, \citenamefont {He}, \citenamefont
  {Ramasse}, \citenamefont {Erni}, \citenamefont {Martin}, \citenamefont {Chu},
  \citenamefont {Pantelides}, \citenamefont {Pennycook},\ and\ \citenamefont
  {Ramesh}}]{yu2012interface}%
  \BibitemOpen
  \bibfield  {author} {\bibinfo {author} {\bibfnamefont {P.}~\bibnamefont
  {Yu}}, \bibinfo {author} {\bibfnamefont {W.}~\bibnamefont {Luo}}, \bibinfo
  {author} {\bibfnamefont {D.}~\bibnamefont {Yi}}, \bibinfo {author}
  {\bibfnamefont {J.~X.}\ \bibnamefont {Zhang}}, \bibinfo {author}
  {\bibfnamefont {M.~D.}\ \bibnamefont {Rossell}}, \bibinfo {author}
  {\bibfnamefont {C.-H.}\ \bibnamefont {Yang}}, \bibinfo {author}
  {\bibfnamefont {L.}~\bibnamefont {You}}, \bibinfo {author} {\bibfnamefont
  {G.}~\bibnamefont {Singh-Bhalla}}, \bibinfo {author} {\bibfnamefont {S.~Y.}\
  \bibnamefont {Yang}}, \bibinfo {author} {\bibfnamefont {Q.}~\bibnamefont
  {He}}, \bibinfo {author} {\bibfnamefont {Q.~M.}\ \bibnamefont {Ramasse}},
  \bibinfo {author} {\bibfnamefont {R.}~\bibnamefont {Erni}}, \bibinfo {author}
  {\bibfnamefont {L.~W.}\ \bibnamefont {Martin}}, \bibinfo {author}
  {\bibfnamefont {Y.~H.}\ \bibnamefont {Chu}}, \bibinfo {author} {\bibfnamefont
  {S.~T.}\ \bibnamefont {Pantelides}}, \bibinfo {author} {\bibfnamefont
  {S.~J.}\ \bibnamefont {Pennycook}},\ and\ \bibinfo {author} {\bibfnamefont
  {R.}~\bibnamefont {Ramesh}},\ }\bibfield  {title} {\bibinfo {title}
  {Interface control of bulk ferroelectric polarization},\ }\href
  {https://doi.org/10.1073/pnas.1117990109} {\bibfield  {journal} {\bibinfo
  {journal} {Proceedings of the National Academy of Sciences}\ }\textbf
  {\bibinfo {volume} {109}},\ \bibinfo {pages} {9710} (\bibinfo {year}
  {2012})}\BibitemShut {NoStop}%
\bibitem [{\citenamefont {Zhong}\ and\ \citenamefont
  {Hansmann}(2017)}]{zhong2017band}%
  \BibitemOpen
  \bibfield  {author} {\bibinfo {author} {\bibfnamefont {Z.}~\bibnamefont
  {Zhong}}\ and\ \bibinfo {author} {\bibfnamefont {P.}~\bibnamefont
  {Hansmann}},\ }\bibfield  {title} {\bibinfo {title} {Band alignment and
  charge transfer in complex oxide interfaces},\ }\href
  {https://doi.org/10.1103/PhysRevX.7.011023} {\bibfield  {journal} {\bibinfo
  {journal} {Physical Review X}\ }\textbf {\bibinfo {volume} {7}},\ \bibinfo
  {pages} {011023} (\bibinfo {year} {2017})}\BibitemShut {NoStop}%
\bibitem [{\citenamefont {He}\ \emph {et~al.}(2010)\citenamefont {He},
  \citenamefont {Borisevich}, \citenamefont {Kalinin}, \citenamefont
  {Pennycook},\ and\ \citenamefont {Pantelides}}]{he2010control}%
  \BibitemOpen
  \bibfield  {author} {\bibinfo {author} {\bibfnamefont {J.}~\bibnamefont
  {He}}, \bibinfo {author} {\bibfnamefont {A.}~\bibnamefont {Borisevich}},
  \bibinfo {author} {\bibfnamefont {S.~V.}\ \bibnamefont {Kalinin}}, \bibinfo
  {author} {\bibfnamefont {S.~J.}\ \bibnamefont {Pennycook}},\ and\ \bibinfo
  {author} {\bibfnamefont {S.~T.}\ \bibnamefont {Pantelides}},\ }\bibfield
  {title} {\bibinfo {title} {Control of octahedral tilts and magnetic
  properties of perovskite oxide heterostructures by substrate symmetry},\
  }\href {https://doi.org/10.1103/PhysRevLett.105.227203} {\bibfield  {journal}
  {\bibinfo  {journal} {Physical Review Letters}\ }\textbf {\bibinfo {volume}
  {105}},\ \bibinfo {pages} {227203} (\bibinfo {year} {2010})}\BibitemShut
  {NoStop}%
\bibitem [{\citenamefont {Borisevich}\ \emph {et~al.}(2010)\citenamefont
  {Borisevich}, \citenamefont {Chang}, \citenamefont {Huijben}, \citenamefont
  {Oxley}, \citenamefont {Okamoto}, \citenamefont {Niranjan}, \citenamefont
  {Burton}, \citenamefont {Tsymbal}, \citenamefont {Chu}, \citenamefont {Yu},
  \citenamefont {Ramesh}, \citenamefont {Kalinin},\ and\ \citenamefont
  {Pennycook}}]{borisevich2010suppression}%
  \BibitemOpen
  \bibfield  {author} {\bibinfo {author} {\bibfnamefont {A.~Y.}\ \bibnamefont
  {Borisevich}}, \bibinfo {author} {\bibfnamefont {H.~J.}\ \bibnamefont
  {Chang}}, \bibinfo {author} {\bibfnamefont {M.}~\bibnamefont {Huijben}},
  \bibinfo {author} {\bibfnamefont {M.~P.}\ \bibnamefont {Oxley}}, \bibinfo
  {author} {\bibfnamefont {S.}~\bibnamefont {Okamoto}}, \bibinfo {author}
  {\bibfnamefont {M.~K.}\ \bibnamefont {Niranjan}}, \bibinfo {author}
  {\bibfnamefont {J.~D.}\ \bibnamefont {Burton}}, \bibinfo {author}
  {\bibfnamefont {E.~Y.}\ \bibnamefont {Tsymbal}}, \bibinfo {author}
  {\bibfnamefont {Y.~H.}\ \bibnamefont {Chu}}, \bibinfo {author} {\bibfnamefont
  {P.}~\bibnamefont {Yu}}, \bibinfo {author} {\bibfnamefont {R.}~\bibnamefont
  {Ramesh}}, \bibinfo {author} {\bibfnamefont {S.~V.}\ \bibnamefont
  {Kalinin}},\ and\ \bibinfo {author} {\bibfnamefont {S.~J.}\ \bibnamefont
  {Pennycook}},\ }\bibfield  {title} {\bibinfo {title} {Suppression of
  octahedral tilts and associated changes in electronic properties at epitaxial
  oxide heterostructure interfaces},\ }\href
  {https://doi.org/10.1103/PhysRevLett.105.087204} {\bibfield  {journal}
  {\bibinfo  {journal} {Physical Review Letters}\ }\textbf {\bibinfo {volume}
  {105}},\ \bibinfo {pages} {087204} (\bibinfo {year} {2010})}\BibitemShut
  {NoStop}%
\bibitem [{\citenamefont {Rondinelli}\ \emph {et~al.}(2012)\citenamefont
  {Rondinelli}, \citenamefont {May},\ and\ \citenamefont
  {Freeland}}]{rondinelli2012control}%
  \BibitemOpen
  \bibfield  {author} {\bibinfo {author} {\bibfnamefont {J.~M.}\ \bibnamefont
  {Rondinelli}}, \bibinfo {author} {\bibfnamefont {S.~J.}\ \bibnamefont
  {May}},\ and\ \bibinfo {author} {\bibfnamefont {J.~W.}\ \bibnamefont
  {Freeland}},\ }\bibfield  {title} {\bibinfo {title} {Control of octahedral
  connectivity in perovskite oxide heterostructures: An emerging route to
  multifunctional materials discovery},\ }\href
  {https://doi.org/10.1557/mrs.2012.49} {\bibfield  {journal} {\bibinfo
  {journal} {MRS Bulletin}\ }\textbf {\bibinfo {volume} {37}},\ \bibinfo
  {pages} {261} (\bibinfo {year} {2012})}\BibitemShut {NoStop}%
\bibitem [{\citenamefont {Aso}\ \emph {et~al.}(2013)\citenamefont {Aso},
  \citenamefont {Kan}, \citenamefont {Shimakawa},\ and\ \citenamefont
  {Kurata}}]{aso2013atomic}%
  \BibitemOpen
  \bibfield  {author} {\bibinfo {author} {\bibfnamefont {R.}~\bibnamefont
  {Aso}}, \bibinfo {author} {\bibfnamefont {D.}~\bibnamefont {Kan}}, \bibinfo
  {author} {\bibfnamefont {Y.}~\bibnamefont {Shimakawa}},\ and\ \bibinfo
  {author} {\bibfnamefont {H.}~\bibnamefont {Kurata}},\ }\bibfield  {title}
  {\bibinfo {title} {Atomic level observation of octahedral distortions at the
  perovskite oxide heterointerface},\ }\href
  {https://doi.org/10.1038/srep02214} {\bibfield  {journal} {\bibinfo
  {journal} {Scientific Reports}\ }\textbf {\bibinfo {volume} {3}},\ \bibinfo
  {pages} {2214} (\bibinfo {year} {2013})}\BibitemShut {NoStop}%
\bibitem [{\citenamefont {Jeong}\ \emph {et~al.}(2020)\citenamefont {Jeong},
  \citenamefont {Han}, \citenamefont {Song}, \citenamefont {Min}, \citenamefont
  {Mohamed}, \citenamefont {Park}, \citenamefont {Lee}, \citenamefont {Jeong},
  \citenamefont {Kim}, \citenamefont {Cho},\ and\ \citenamefont
  {Choi}}]{jeong2020propagation}%
  \BibitemOpen
  \bibfield  {author} {\bibinfo {author} {\bibfnamefont {S.~G.}\ \bibnamefont
  {Jeong}}, \bibinfo {author} {\bibfnamefont {G.}~\bibnamefont {Han}}, \bibinfo
  {author} {\bibfnamefont {S.}~\bibnamefont {Song}}, \bibinfo {author}
  {\bibfnamefont {T.}~\bibnamefont {Min}}, \bibinfo {author} {\bibfnamefont
  {A.~Y.}\ \bibnamefont {Mohamed}}, \bibinfo {author} {\bibfnamefont
  {S.}~\bibnamefont {Park}}, \bibinfo {author} {\bibfnamefont {J.}~\bibnamefont
  {Lee}}, \bibinfo {author} {\bibfnamefont {H.~Y.}\ \bibnamefont {Jeong}},
  \bibinfo {author} {\bibfnamefont {Y.-M.}\ \bibnamefont {Kim}}, \bibinfo
  {author} {\bibfnamefont {D.-Y.}\ \bibnamefont {Cho}},\ and\ \bibinfo {author}
  {\bibfnamefont {W.~S.}\ \bibnamefont {Choi}},\ }\bibfield  {title} {\bibinfo
  {title} {Propagation control of octahedral tilt in {SrRuO}$_3$ via artificial
  heterostructuring},\ }\href {https://doi.org/10.1002/advs.202001643}
  {\bibfield  {journal} {\bibinfo  {journal} {Advanced Science}\ }\textbf
  {\bibinfo {volume} {7}},\ \bibinfo {pages} {2001643} (\bibinfo {year}
  {2020})}\BibitemShut {NoStop}%
\bibitem [{\citenamefont {Morozovska}\ \emph
  {et~al.}(2012{\natexlab{a}})\citenamefont {Morozovska}, \citenamefont
  {Eliseev}, \citenamefont {Bravina}, \citenamefont {Borisevich},\ and\
  \citenamefont {Kalinin}}]{morozovska2012roto}%
  \BibitemOpen
  \bibfield  {author} {\bibinfo {author} {\bibfnamefont {A.~N.}\ \bibnamefont
  {Morozovska}}, \bibinfo {author} {\bibfnamefont {E.~A.}\ \bibnamefont
  {Eliseev}}, \bibinfo {author} {\bibfnamefont {S.~L.}\ \bibnamefont
  {Bravina}}, \bibinfo {author} {\bibfnamefont {A.~Y.}\ \bibnamefont
  {Borisevich}},\ and\ \bibinfo {author} {\bibfnamefont {S.~V.}\ \bibnamefont
  {Kalinin}},\ }\bibfield  {title} {\bibinfo {title} {Roto-flexoelectric
  coupling impact on the phase diagrams and pyroelectricity of thin {SrTiO}$_3$
  films},\ }\href {https://doi.org/10.1063/1.4752397} {\bibfield  {journal}
  {\bibinfo  {journal} {Journal of Applied Physics}\ }\textbf {\bibinfo
  {volume} {112}},\ \bibinfo {pages} {064111} (\bibinfo {year}
  {2012}{\natexlab{a}})}\BibitemShut {NoStop}%
\bibitem [{\citenamefont {Schiaffino}\ and\ \citenamefont
  {Stengel}(2017)}]{schiaffino2017macroscopic}%
  \BibitemOpen
  \bibfield  {author} {\bibinfo {author} {\bibfnamefont {A.}~\bibnamefont
  {Schiaffino}}\ and\ \bibinfo {author} {\bibfnamefont {M.}~\bibnamefont
  {Stengel}},\ }\bibfield  {title} {\bibinfo {title} {Macroscopic polarization
  from antiferrodistortive cycloids in ferroelastic {SrTiO}$_3$},\ }\href
  {https://doi.org/10.1103/PhysRevLett.119.137601} {\bibfield  {journal}
  {\bibinfo  {journal} {Physical Review Letters}\ }\textbf {\bibinfo {volume}
  {119}},\ \bibinfo {pages} {137601} (\bibinfo {year} {2017})}\BibitemShut
  {NoStop}%
\bibitem [{\citenamefont {Soumyanarayanan}\ \emph {et~al.}(2016)\citenamefont
  {Soumyanarayanan}, \citenamefont {Reyren}, \citenamefont {Fert},\ and\
  \citenamefont {Panagopoulos}}]{soumyanarayanan2016emergent}%
  \BibitemOpen
  \bibfield  {author} {\bibinfo {author} {\bibfnamefont {A.}~\bibnamefont
  {Soumyanarayanan}}, \bibinfo {author} {\bibfnamefont {N.}~\bibnamefont
  {Reyren}}, \bibinfo {author} {\bibfnamefont {A.}~\bibnamefont {Fert}},\ and\
  \bibinfo {author} {\bibfnamefont {C.}~\bibnamefont {Panagopoulos}},\
  }\bibfield  {title} {\bibinfo {title} {Emergent phenomena induced by
  spin-orbit coupling at surfaces and interfaces},\ }\href@noop {} {\bibfield
  {journal} {\bibinfo  {journal} {Nature}\ }\textbf {\bibinfo {volume} {539}},\
  \bibinfo {pages} {509} (\bibinfo {year} {2016})}\BibitemShut {NoStop}%
\bibitem [{\citenamefont {Gu}\ \emph {et~al.}(2019)\citenamefont {Gu},
  \citenamefont {Wei}, \citenamefont {Xu}, \citenamefont {Zhang}, \citenamefont
  {Wang}, \citenamefont {Li}, \citenamefont {Saleem}, \citenamefont {Chang},
  \citenamefont {Sun}, \citenamefont {Song}, \citenamefont {Feng},
  \citenamefont {Zhong}, \citenamefont {Liu}, \citenamefont {Zhang},
  \citenamefont {Zhu},\ and\ \citenamefont {Pan}}]{gu2019interfacial}%
  \BibitemOpen
  \bibfield  {author} {\bibinfo {author} {\bibfnamefont {Y.}~\bibnamefont
  {Gu}}, \bibinfo {author} {\bibfnamefont {Y.-W.}\ \bibnamefont {Wei}},
  \bibinfo {author} {\bibfnamefont {K.}~\bibnamefont {Xu}}, \bibinfo {author}
  {\bibfnamefont {H.}~\bibnamefont {Zhang}}, \bibinfo {author} {\bibfnamefont
  {F.}~\bibnamefont {Wang}}, \bibinfo {author} {\bibfnamefont {F.}~\bibnamefont
  {Li}}, \bibinfo {author} {\bibfnamefont {M.~S.}\ \bibnamefont {Saleem}},
  \bibinfo {author} {\bibfnamefont {C.-Z.}\ \bibnamefont {Chang}}, \bibinfo
  {author} {\bibfnamefont {J.}~\bibnamefont {Sun}}, \bibinfo {author}
  {\bibfnamefont {C.}~\bibnamefont {Song}}, \bibinfo {author} {\bibfnamefont
  {J.}~\bibnamefont {Feng}}, \bibinfo {author} {\bibfnamefont {X.}~\bibnamefont
  {Zhong}}, \bibinfo {author} {\bibfnamefont {W.}~\bibnamefont {Liu}}, \bibinfo
  {author} {\bibfnamefont {Z.}~\bibnamefont {Zhang}}, \bibinfo {author}
  {\bibfnamefont {J.}~\bibnamefont {Zhu}},\ and\ \bibinfo {author}
  {\bibfnamefont {F.}~\bibnamefont {Pan}},\ }\bibfield  {title} {\bibinfo
  {title} {Interfacial oxygen-octahedral-tilting-driven electrically tunable
  topological {H}all effect in ultrathin {SrRuO$_3$} films},\ }\href
  {https://doi.org/10.1088/1361-6463/ab2fe8} {\bibfield  {journal} {\bibinfo
  {journal} {J. Phys. D: Appl. Phys.}\ }\textbf {\bibinfo {volume} {52}},\
  \bibinfo {pages} {404001} (\bibinfo {year} {2019})}\BibitemShut {NoStop}%
\bibitem [{\citenamefont {Lim}\ \emph {et~al.}(2022)\citenamefont {Lim},
  \citenamefont {Khoo}, \citenamefont {Zhou}, \citenamefont {Omar},
  \citenamefont {Yang}, \citenamefont {Laskowski},\ and\ \citenamefont
  {Ariando}}]{lim2022oxygen}%
  \BibitemOpen
  \bibfield  {author} {\bibinfo {author} {\bibfnamefont {Z.~S.}\ \bibnamefont
  {Lim}}, \bibinfo {author} {\bibfnamefont {A.~K.~H.}\ \bibnamefont {Khoo}},
  \bibinfo {author} {\bibfnamefont {Z.}~\bibnamefont {Zhou}}, \bibinfo {author}
  {\bibfnamefont {G.~J.}\ \bibnamefont {Omar}}, \bibinfo {author}
  {\bibfnamefont {P.}~\bibnamefont {Yang}}, \bibinfo {author} {\bibfnamefont
  {R.}~\bibnamefont {Laskowski}},\ and\ \bibinfo {author} {\bibfnamefont
  {A.}~\bibnamefont {Ariando}},\ }\href@noop {} {\bibinfo {title} {Oxygen
  octahedral tilt controlled topological {H}all effect in epitaxial and
  freestanding {SrRuO$_3$}/{SrIrO$_3$} heterostructures}},\ \bibinfo
  {howpublished} {arXiv:2204.06174} (\bibinfo {year} {2022})\BibitemShut
  {NoStop}%
\bibitem [{SM()}]{SM}%
  \BibitemOpen
  \href@noop {} {}\bibinfo {note} {See Supplemental Material at [URL will be
  inserted by publisher] for sample growth and characterisation, the STEM
  measurement and corrections, the multislice simulations, the tilt read-out,
  the fits, the first-principles calculations and the design rule}\BibitemShut
  {NoStop}%
\bibitem [{\citenamefont {Benedek}\ and\ \citenamefont
  {Fennie}(2013)}]{benedek2013why}%
  \BibitemOpen
  \bibfield  {author} {\bibinfo {author} {\bibfnamefont {N.~A.}\ \bibnamefont
  {Benedek}}\ and\ \bibinfo {author} {\bibfnamefont {C.~J.}\ \bibnamefont
  {Fennie}},\ }\bibfield  {title} {\bibinfo {title} {Why are there so few
  perovskite ferroelectrics?},\ }\href {https://doi.org/10.1021/jp402046t}
  {\bibfield  {journal} {\bibinfo  {journal} {J. Phys. Chem. C}\ }\textbf
  {\bibinfo {volume} {117}},\ \bibinfo {pages} {13339} (\bibinfo {year}
  {2013})}\BibitemShut {NoStop}%
\bibitem [{\citenamefont {Cho}\ \emph {et~al.}(2021)\citenamefont {Cho},
  \citenamefont {Jeong}, \citenamefont {Kwon}, \citenamefont {Song},
  \citenamefont {Han}, \citenamefont {Han}, \citenamefont {Park}, \citenamefont
  {Choi}, \citenamefont {Lee},\ and\ \citenamefont {Choi}}]{cho2021tailoring}%
  \BibitemOpen
  \bibfield  {author} {\bibinfo {author} {\bibfnamefont {S.~W.}\ \bibnamefont
  {Cho}}, \bibinfo {author} {\bibfnamefont {S.~G.}\ \bibnamefont {Jeong}},
  \bibinfo {author} {\bibfnamefont {H.~Y.}\ \bibnamefont {Kwon}}, \bibinfo
  {author} {\bibfnamefont {S.}~\bibnamefont {Song}}, \bibinfo {author}
  {\bibfnamefont {S.}~\bibnamefont {Han}}, \bibinfo {author} {\bibfnamefont
  {J.~H.}\ \bibnamefont {Han}}, \bibinfo {author} {\bibfnamefont
  {S.}~\bibnamefont {Park}}, \bibinfo {author} {\bibfnamefont {W.~S.}\
  \bibnamefont {Choi}}, \bibinfo {author} {\bibfnamefont {S.}~\bibnamefont
  {Lee}},\ and\ \bibinfo {author} {\bibfnamefont {J.~W.}\ \bibnamefont
  {Choi}},\ }\bibfield  {title} {\bibinfo {title} {Tailoring topological {H}all
  effect in {SrRuO}$_3$/{SrTiO}$_3$ superlattices},\ }\href
  {https://doi.org/10.1016/j.actamat.2021.117153} {\bibfield  {journal}
  {\bibinfo  {journal} {Acta Materialia}\ }\textbf {\bibinfo {volume} {216}},\
  \bibinfo {pages} {117153} (\bibinfo {year} {2021})}\BibitemShut {NoStop}%
\bibitem [{\citenamefont {Matsuno}\ \emph {et~al.}(2016)\citenamefont
  {Matsuno}, \citenamefont {Ogawa}, \citenamefont {Yasuda}, \citenamefont
  {Kagawa}, \citenamefont {Koshibae}, \citenamefont {Nagaosa}, \citenamefont
  {Tokura},\ and\ \citenamefont {Kawasaki}}]{matsuno2016interface}%
  \BibitemOpen
  \bibfield  {author} {\bibinfo {author} {\bibfnamefont {J.}~\bibnamefont
  {Matsuno}}, \bibinfo {author} {\bibfnamefont {N.}~\bibnamefont {Ogawa}},
  \bibinfo {author} {\bibfnamefont {K.}~\bibnamefont {Yasuda}}, \bibinfo
  {author} {\bibfnamefont {F.}~\bibnamefont {Kagawa}}, \bibinfo {author}
  {\bibfnamefont {W.}~\bibnamefont {Koshibae}}, \bibinfo {author}
  {\bibfnamefont {N.}~\bibnamefont {Nagaosa}}, \bibinfo {author} {\bibfnamefont
  {Y.}~\bibnamefont {Tokura}},\ and\ \bibinfo {author} {\bibfnamefont
  {M.}~\bibnamefont {Kawasaki}},\ }\bibfield  {title} {\bibinfo {title}
  {Interface-driven topological {Hall} effect in {SrRuO$_3$}--{SrIrO$_3$}
  bilayer},\ }\href {https://doi.org/10.1126/sciadv.1600304} {\bibfield
  {journal} {\bibinfo  {journal} {Science Advances}\ }\textbf {\bibinfo
  {volume} {2}},\ \bibinfo {pages} {e1600304} (\bibinfo {year}
  {2016})}\BibitemShut {NoStop}%
\bibitem [{\citenamefont {Kimbell}\ \emph {et~al.}(2022)\citenamefont
  {Kimbell}, \citenamefont {Kim}, \citenamefont {Wu}, \citenamefont {Cuoco},\
  and\ \citenamefont {Robinson}}]{kimbell2022challenges}%
  \BibitemOpen
  \bibfield  {author} {\bibinfo {author} {\bibfnamefont {G.}~\bibnamefont
  {Kimbell}}, \bibinfo {author} {\bibfnamefont {C.}~\bibnamefont {Kim}},
  \bibinfo {author} {\bibfnamefont {W.}~\bibnamefont {Wu}}, \bibinfo {author}
  {\bibfnamefont {M.}~\bibnamefont {Cuoco}},\ and\ \bibinfo {author}
  {\bibfnamefont {J.~W.~A.}\ \bibnamefont {Robinson}},\ }\bibfield  {title}
  {\bibinfo {title} {Challenges in identifying chiral spin textures via the
  topological {Hall} effect},\ }\href
  {https://doi.org/10.1038/s43246-022-00238-2} {\bibfield  {journal} {\bibinfo
  {journal} {Commun. Mater.}\ }\textbf {\bibinfo {volume} {3}},\ \bibinfo
  {pages} {19} (\bibinfo {year} {2022})}\BibitemShut {NoStop}%
\bibitem [{\citenamefont {Malsch}\ \emph {et~al.}(2020)\citenamefont {Malsch},
  \citenamefont {Ivaneyko}, \citenamefont {Milde}, \citenamefont {Wysocki},
  \citenamefont {Yang}, \citenamefont {van Loosdrecht}, \citenamefont
  {Lindfors-Vrejoiu},\ and\ \citenamefont {Eng}}]{malsch2020correlating}%
  \BibitemOpen
  \bibfield  {author} {\bibinfo {author} {\bibfnamefont {G.}~\bibnamefont
  {Malsch}}, \bibinfo {author} {\bibfnamefont {D.}~\bibnamefont {Ivaneyko}},
  \bibinfo {author} {\bibfnamefont {P.}~\bibnamefont {Milde}}, \bibinfo
  {author} {\bibfnamefont {L.}~\bibnamefont {Wysocki}}, \bibinfo {author}
  {\bibfnamefont {L.}~\bibnamefont {Yang}}, \bibinfo {author} {\bibfnamefont
  {P.~H.~M.}\ \bibnamefont {van Loosdrecht}}, \bibinfo {author} {\bibfnamefont
  {I.}~\bibnamefont {Lindfors-Vrejoiu}},\ and\ \bibinfo {author} {\bibfnamefont
  {L.~M.}\ \bibnamefont {Eng}},\ }\bibfield  {title} {\bibinfo {title}
  {Correlating the nanoscale structural, magnetic, and magneto-transport
  properties in {SrRuO$_3$}-based perovskite thin films: implications for oxide
  skyrmion devices},\ }\href {https://doi.org/10.1021/acsanm.9b01918}
  {\bibfield  {journal} {\bibinfo  {journal} {ACS Appl. Nano Mater.}\ }\textbf
  {\bibinfo {volume} {3}},\ \bibinfo {pages} {1182} (\bibinfo {year}
  {2020})}\BibitemShut {NoStop}%
\bibitem [{\citenamefont {Bern}\ and\ \citenamefont
  {Ziese}(2013)}]{bern2013magnetotransport}%
  \BibitemOpen
  \bibfield  {author} {\bibinfo {author} {\bibfnamefont {F.}~\bibnamefont
  {Bern}}\ and\ \bibinfo {author} {\bibfnamefont {M.}~\bibnamefont {Ziese}},\
  }\bibfield  {title} {\bibinfo {title} {Magnetotransport and {H}all effect
  studies of {SrRuO}$_3$/{SrTiO}$_3$ superlattices},\ }\href
  {https://doi.org/10.1051/epjconf/20134015013} {\bibfield  {journal} {\bibinfo
   {journal} {EPJ Web of Conferences}\ }\textbf {\bibinfo {volume} {40}},\
  \bibinfo {pages} {15013} (\bibinfo {year} {2013})}\BibitemShut {NoStop}%
\bibitem [{\citenamefont {Madsen}\ and\ \citenamefont
  {Susi}(2021)}]{madsen2021abtem}%
  \BibitemOpen
  \bibfield  {author} {\bibinfo {author} {\bibfnamefont {J.}~\bibnamefont
  {Madsen}}\ and\ \bibinfo {author} {\bibfnamefont {T.}~\bibnamefont {Susi}},\
  }\bibfield  {title} {\bibinfo {title} {The {abTEM} code: transmission
  electron microscopy from first principles},\ }\href
  {https://doi.org/10.12688/openreseurope.13015.1} {\bibfield  {journal}
  {\bibinfo  {journal} {Open Research Europe}\ }\textbf {\bibinfo {volume}
  {1}},\ \bibinfo {pages} {24} (\bibinfo {year} {2021})}\BibitemShut {NoStop}%
\bibitem [{\citenamefont {Giannozzi}\ \emph {et~al.}(2009)\citenamefont
  {Giannozzi}, \citenamefont {Baroni}, \citenamefont {Bonini}, \citenamefont
  {Calandra} \emph {et~al.}}]{giannozzi2009quantum}%
  \BibitemOpen
  \bibfield  {author} {\bibinfo {author} {\bibfnamefont {P.}~\bibnamefont
  {Giannozzi}}, \bibinfo {author} {\bibfnamefont {S.}~\bibnamefont {Baroni}},
  \bibinfo {author} {\bibfnamefont {N.}~\bibnamefont {Bonini}}, \bibinfo
  {author} {\bibfnamefont {M.}~\bibnamefont {Calandra}}, \emph {et~al.},\
  }\bibfield  {title} {\bibinfo {title} {{QUANTUM ESPRESSO}: a modular and
  open-source software project for quantum simulations of materials},\ }\href
  {https://doi.org/10.1088/0953-8984/21/39/395502} {\bibfield  {journal}
  {\bibinfo  {journal} {J. Phys.: Condens. Matter}\ }\textbf {\bibinfo {volume}
  {21}},\ \bibinfo {pages} {395502} (\bibinfo {year} {2009})}\BibitemShut
  {NoStop}%
\bibitem [{\citenamefont {Perdew}\ \emph {et~al.}(2008)\citenamefont {Perdew},
  \citenamefont {Ruzsinszky}, \citenamefont {Csonka}, \citenamefont {Vydrov},
  \citenamefont {Scuseria}, \citenamefont {Constantin}, \citenamefont {Zhou},\
  and\ \citenamefont {Burke}}]{perdew2008restoring}%
  \BibitemOpen
  \bibfield  {author} {\bibinfo {author} {\bibfnamefont {J.~P.}\ \bibnamefont
  {Perdew}}, \bibinfo {author} {\bibfnamefont {A.}~\bibnamefont {Ruzsinszky}},
  \bibinfo {author} {\bibfnamefont {G.~I.}\ \bibnamefont {Csonka}}, \bibinfo
  {author} {\bibfnamefont {O.~A.}\ \bibnamefont {Vydrov}}, \bibinfo {author}
  {\bibfnamefont {G.~E.}\ \bibnamefont {Scuseria}}, \bibinfo {author}
  {\bibfnamefont {L.~A.}\ \bibnamefont {Constantin}}, \bibinfo {author}
  {\bibfnamefont {X.}~\bibnamefont {Zhou}},\ and\ \bibinfo {author}
  {\bibfnamefont {K.}~\bibnamefont {Burke}},\ }\bibfield  {title} {\bibinfo
  {title} {Restoring the density-gradient expansion for exchange in solids and
  surfaces},\ }\href {https://doi.org/10.1103/PhysRevLett.100.136406}
  {\bibfield  {journal} {\bibinfo  {journal} {Phys. Rev. Lett.}\ }\textbf
  {\bibinfo {volume} {100}},\ \bibinfo {pages} {136406} (\bibinfo {year}
  {2008})}\BibitemShut {NoStop}%
\bibitem [{\citenamefont {Garrity}\ \emph {et~al.}(2014)\citenamefont
  {Garrity}, \citenamefont {Bennett}, \citenamefont {Rabe},\ and\ \citenamefont
  {Vanderbilt}}]{garrity2014pseudopotentials}%
  \BibitemOpen
  \bibfield  {author} {\bibinfo {author} {\bibfnamefont {K.~F.}\ \bibnamefont
  {Garrity}}, \bibinfo {author} {\bibfnamefont {J.~W.}\ \bibnamefont
  {Bennett}}, \bibinfo {author} {\bibfnamefont {K.~M.}\ \bibnamefont {Rabe}},\
  and\ \bibinfo {author} {\bibfnamefont {D.}~\bibnamefont {Vanderbilt}},\
  }\bibfield  {title} {\bibinfo {title} {Pseudopotentials for high-throughput
  {DFT} calculations},\ }\href
  {https://doi.org/10.1016/j.commatsci.2013.08.053} {\bibfield  {journal}
  {\bibinfo  {journal} {Comput. Mater. Sci.}\ }\textbf {\bibinfo {volume}
  {81}},\ \bibinfo {pages} {446} (\bibinfo {year} {2014})}\BibitemShut
  {NoStop}%
\bibitem [{\citenamefont {Marzari}\ \emph {et~al.}(1999)\citenamefont
  {Marzari}, \citenamefont {Vanderbilt}, \citenamefont {De~Vita},\ and\
  \citenamefont {Payne}}]{marzari1999thermal}%
  \BibitemOpen
  \bibfield  {author} {\bibinfo {author} {\bibfnamefont {N.}~\bibnamefont
  {Marzari}}, \bibinfo {author} {\bibfnamefont {D.}~\bibnamefont {Vanderbilt}},
  \bibinfo {author} {\bibfnamefont {A.}~\bibnamefont {De~Vita}},\ and\ \bibinfo
  {author} {\bibfnamefont {M.~C.}\ \bibnamefont {Payne}},\ }\bibfield  {title}
  {\bibinfo {title} {Thermal contraction and disordering of the {Al}(110)
  surface},\ }\href {https://doi.org/10.1103/PhysRevLett.82.3296} {\bibfield
  {journal} {\bibinfo  {journal} {Phys. Rev. Lett.}\ }\textbf {\bibinfo
  {volume} {82}},\ \bibinfo {pages} {3296} (\bibinfo {year}
  {1999})}\BibitemShut {NoStop}%
\bibitem [{\citenamefont {Masys}\ and\ \citenamefont
  {Jonauskas}(2016)}]{masys2016crystalline}%
  \BibitemOpen
  \bibfield  {author} {\bibinfo {author} {\bibfnamefont {{\v{S}}.}~\bibnamefont
  {Masys}}\ and\ \bibinfo {author} {\bibfnamefont {V.}~\bibnamefont
  {Jonauskas}},\ }\bibfield  {title} {\bibinfo {title} {On the crystalline
  structure of orthorhombic {SrRuO}$_3$: A benchmark study of {DFT}
  functionals},\ }\href {https://doi.org/10.1016/j.commatsci.2016.07.019}
  {\bibfield  {journal} {\bibinfo  {journal} {Comput. Mater. Sci.}\ }\textbf
  {\bibinfo {volume} {124}},\ \bibinfo {pages} {78} (\bibinfo {year}
  {2016})}\BibitemShut {NoStop}%
\bibitem [{\citenamefont {Zhang}\ \emph {et~al.}(2022)\citenamefont {Zhang},
  \citenamefont {Penn}, \citenamefont {Wysocki}, \citenamefont {Zhang},
  \citenamefont {van Loosdrecht}, \citenamefont {Kornblum}, \citenamefont
  {LeBeau}, \citenamefont {Lindfors-Vrejoiu},\ and\ \citenamefont
  {Kumah}}]{zhang2022thickness}%
  \BibitemOpen
  \bibfield  {author} {\bibinfo {author} {\bibfnamefont {X.}~\bibnamefont
  {Zhang}}, \bibinfo {author} {\bibfnamefont {A.~N.}\ \bibnamefont {Penn}},
  \bibinfo {author} {\bibfnamefont {L.}~\bibnamefont {Wysocki}}, \bibinfo
  {author} {\bibfnamefont {Z.}~\bibnamefont {Zhang}}, \bibinfo {author}
  {\bibfnamefont {P.~H.~M.}\ \bibnamefont {van Loosdrecht}}, \bibinfo {author}
  {\bibfnamefont {L.}~\bibnamefont {Kornblum}}, \bibinfo {author}
  {\bibfnamefont {J.~M.}\ \bibnamefont {LeBeau}}, \bibinfo {author}
  {\bibfnamefont {I.}~\bibnamefont {Lindfors-Vrejoiu}},\ and\ \bibinfo {author}
  {\bibfnamefont {D.~P.}\ \bibnamefont {Kumah}},\ }\bibfield  {title} {\bibinfo
  {title} {Thickness and temperature dependence of the atomic-scale structure
  of {SrRuO}$_3$ thin films},\ }\href {https://doi.org/10.1063/5.0087791}
  {\bibfield  {journal} {\bibinfo  {journal} {APL Mater.}\ }\textbf {\bibinfo
  {volume} {10}},\ \bibinfo {pages} {051107} (\bibinfo {year}
  {2022})}\BibitemShut {NoStop}%
\bibitem [{\citenamefont {Morozovska}\ \emph
  {et~al.}(2012{\natexlab{b}})\citenamefont {Morozovska}, \citenamefont
  {Eliseev}, \citenamefont {Glinchuk}, \citenamefont {Chen},\ and\
  \citenamefont {Gopalan}}]{morozovska2012}%
  \BibitemOpen
  \bibfield  {author} {\bibinfo {author} {\bibfnamefont {A.~N.}\ \bibnamefont
  {Morozovska}}, \bibinfo {author} {\bibfnamefont {E.~A.}\ \bibnamefont
  {Eliseev}}, \bibinfo {author} {\bibfnamefont {M.~D.}\ \bibnamefont
  {Glinchuk}}, \bibinfo {author} {\bibfnamefont {L.-Q.}\ \bibnamefont {Chen}},\
  and\ \bibinfo {author} {\bibfnamefont {V.}~\bibnamefont {Gopalan}},\
  }\bibfield  {title} {\bibinfo {title} {Interfacial polarization and
  pyroelectricity in antiferrodistortive structures induced by a flexoelectric
  effect and rotostriction},\ }\href
  {https://doi.org/10.1103/PhysRevB.85.094107} {\bibfield  {journal} {\bibinfo
  {journal} {Physical Review B}\ }\textbf {\bibinfo {volume} {85}},\ \bibinfo
  {pages} {094107} (\bibinfo {year} {2012}{\natexlab{b}})}\BibitemShut
  {NoStop}%
\bibitem [{\citenamefont {Lin}\ \emph {et~al.}(2022)\citenamefont {Lin},
  \citenamefont {Sun}, \citenamefont {He}, \citenamefont {Li}, \citenamefont
  {Zhong}, \citenamefont {Gao}, \citenamefont {Zhao}, \citenamefont {Zhang},\
  and\ \citenamefont {Wang}}]{lin2022colossal}%
  \BibitemOpen
  \bibfield  {author} {\bibinfo {author} {\bibfnamefont {J.~L.}\ \bibnamefont
  {Lin}}, \bibinfo {author} {\bibfnamefont {Y.}~\bibnamefont {Sun}}, \bibinfo
  {author} {\bibfnamefont {R.}~\bibnamefont {He}}, \bibinfo {author}
  {\bibfnamefont {Y.}~\bibnamefont {Li}}, \bibinfo {author} {\bibfnamefont
  {Z.}~\bibnamefont {Zhong}}, \bibinfo {author} {\bibfnamefont
  {P.}~\bibnamefont {Gao}}, \bibinfo {author} {\bibfnamefont {X.}~\bibnamefont
  {Zhao}}, \bibinfo {author} {\bibfnamefont {Z.}~\bibnamefont {Zhang}},\ and\
  \bibinfo {author} {\bibfnamefont {Z.~J.}\ \bibnamefont {Wang}},\ }\bibfield
  {title} {\bibinfo {title} {Colossal room-temperature ferroelectric
  polarizations in {SrTiO}$_3$/{SrRuO}$_3$ superlattices induced by oxygen
  vacancies},\ }\href {https://doi.org/10.1021/acs.nanolett.2c02175} {\bibfield
   {journal} {\bibinfo  {journal} {Nano Letters}\ }\textbf {\bibinfo {volume}
  {22}},\ \bibinfo {pages} {7104} (\bibinfo {year} {2022})}\BibitemShut
  {NoStop}%
\end{thebibliography}%
\end{document}